\newif\ifblindreview
\blindreviewfalse

\newif\ifpreprint
\preprinttrue

\ifblindreview
  \documentclass[manuscript,screen,review,anonymous]{acmart}
\else
  \ifpreprint
    \documentclass[acmsmall,screen,nonacm]{acmart}
  \else
    \documentclass[acmsmall,screen]{acmart}
  \fi
\fi

\acmJournal{TOMS}

\ifblindreview
  \setcopyright{none}
\else
  \ifpreprint
    \setcopyright{none}
  \else
    \setcopyright{acmlicensed}
  \fi
\fi

\AtBeginDocument{%
  }

\copyrightyear{2026}
\acmYear{2027}
\acmDOI{XXXXXXX.XXXXXXX}

\usepackage{array}
\usepackage{tabularx}
\usepackage{listings}
\usepackage{algorithm}
\usepackage{algorithmic}

\newcommand{\lib}{\texttt{aad}}            

\newcommand{\rul}[1]{\textsf{R#1}}
\newcommand{\V}[1]{\textsf{V#1}}

\newcommand{\variant}[1]{\texttt{#1}}

\begin{document}

\title[Agent-written tapeless adjoints]{Agent-written tapeless adjoints: a rule-constrained writer–reviewer
procedure for hand-style reverse-mode automatic differentiation in C++ and CUDA}

\author{Andrew Green}
\email{a.green23@herts.ac.uk}
\orcid{0000-0003-0081-359X}
\correspondingauthor
\affiliation{%
  \institution{Centre for Astrophysics Research (CAR),
Department of Physics, Astronomy and Mathematics,
School of Physics, Engineering \& Computer Science,
University of Hertfordshire}
  \city{Hatfield}
  \state{Hertfordshire}
  \country{United Kingdom}
}

\author{Carolyn Devereux}
\orcid{0000-0003-4407-8443}
\affiliation{%
  \institution{Centre for Astrophysics Research (CAR),
Department of Physics, Astronomy and Mathematics,
School of Physics, Engineering \& Computer Science,
University of Hertfordshire}
  \city{Hatfield}
  \state{Hertfordshire}
  \country{United Kingdom}}

\author{Raimund Kirner}
\orcid{0000-0003-3921-6813}
\affiliation{%
  \institution{Centre for AI and Robotics Research,
Cybersecurity and Computing Systems
Networks and Security Research Centre,
Department of Computer Science,
School of Physics, Engineering \& Computer Science,
University of Hertfordshire}
  \city{Hatfield}
  \state{Hertfordshire}
  \country{United Kingdom}}

\author{Uwe Naumann}
\orcid{0000-0002-7518-5922}
\affiliation{%
 \institution{Software and Tools for Computational Engineering, RWTH Aachen University}
 \city{Aachen}
 \state{North Rhine-Westphalia}
 \country{Germany}}

\renewcommand{\shortauthors}{Green et al.}

\begin{abstract}
Reverse-mode automatic differentiation is central to optimisation, inverse problems and gradient-based inference. Handwritten adjoints offer control over execution time, memory use and parallel execution but require specialist effort to construct, verify and maintain. We present agent-written tapeless adjoints for automating source-level adjoint construction and maintenance. A header-only C++20/CUDA library shares expression text between forward and reverse assignments. Nine construction rules govern reversal, control flow, intermediate storage and execution semantics. Separate writer and reviewer agents construct and inspect adjoints, with an independent verification harness assessing correctness.

Across 264 study runs covering GradBench problems, five classical numerical kernels and twelve functions from MAGRATHEA, an open-source planetary-interior modelling code, every target ultimately received a verified adjoint. No full-procedure run produced a false success, and hidden tests identified no incorrect verified adjoints. The adjoints generally outperformed CoDiPack on shallow workloads; the complete MAGRATHEA objective and gradient cost 1.54--1.78 primal solves. Deep compositions incurred recomputation costs but avoided large operation tapes. The reviewer detected a defect missed by numerical tests, and dependency tracking identified all 63 value-changing maintenance mutations. Silent gradient errors in tested Enzyme configurations reinforce the importance of independent verification. The approach enables inspectable, maintainable scientific adjoints, with performance, verification and token-cost trade-offs.
\end{abstract}



\received{16 December 2026}

\maketitle

\section{Introduction}\label{sec:intro}

Gradients of numerical models are central to optimisation, inverse problems, sensitivity analysis and increasingly Bayesian inference, where gradient-based samplers such as Hamiltonian Monte Carlo (HMC) can be considerably more efficient in high dimensions than random-walk Markov-Chain Monte Carlo (MCMC)
\citep{Neal2011a,Homan2014a}. The choice between forward- (tangent) and reverse-mode (adjoint) automatic differentiation (AD) depends on the number of inputs and outputs. Tangent mode typically costs twice the primal evaluation per seeded input direction. In contrast, adjoint mode can compute derivatives with respect to all inputs for a single seeded output at a cost of as little as 3--5 times the primal evaluation \citep{Naumann2012a}. Adjoint mode is therefore especially attractive for single-objective optimisation and likelihood-based inference in high-dimensional parameter spaces.

Despite these advantages, implementing efficient adjoints for existing numerical software remains challenging. Operator overloading approaches generally require a runtime tape, which can impose considerable memory and execution costs, particularly on accelerators. Source-transformation and compiler-level approaches can reduce these costs but may impose restrictions on language features, compilers and development toolchains. Handwritten adjoints offer explicit control over intermediate storage, recomputation and parallel execution, but require considerable expertise to derive, verify and maintain. Changes to the primal code may invalidate an existing adjoint without producing compilation or runtime errors.

The primary objective of this work is to determine whether coding agents can construct and sustain efficient source-level adjoints for existing scientific C++ and CUDA software through a controlled and inspectable
procedure. The intended users are developers of numerical and scientific software who need the performance and memory efficiency of hand-written adjoints while reducing the associated manual implementation and maintenance effort.

We develop a header-only C++20/CUDA tapeless adjoint differentiation library in which primal and adjoint assignments share the same expression text but have different execution semantics. We implement the reverse sweep explicitly in source code without recording a runtime tape.

Nine rules govern adjoint construction, organised into three groups:
\begin{enumerate}
\item R1--R3 establish a reversible statement sequence through single assignment, excluding self-aliasing and mirroring the reversal of the forward statements.

\item R4--R6 extend reversal to control flow and mutable state by retaining branch decisions, reversing executed loop iterations and preserving overwritten primal values.

\item R7--R9 preserve differentiation and execution semantics by appropriately treating passive quantities, copying values without copying adjoint accumulators, and restricting device-specific operations.
\end{enumerate}
These rules provide a systematic construction discipline whose structural requirements can be checked by inspection. Section~\ref{sec:rules} presents their detailed formulation and mathematical justification.

The agentic procedure is implemented using Claude Code (Opus 5.5), with project-specific instructions, technical skills and two separate agent roles: an adjoint writer and an adjoint reviewer. The writer constructs the adjoint code, and the reviewer examines the implementation against the construction rules. Correctness is
subsequently assessed by a verification harness outside the control of either agent. Verification includes finite-difference benchmarking, tangent--adjoint consistency, execution-contract checks and, for CUDA, host/device code consistency tests. Blinded derivation tasks and experimenter-written hidden tests provide additional evidence of reliability. The system also detects changes to primal source code and automatically regenerates affected adjoints.

The study addresses four research questions about the correctness, performance, and maintainability of agent-written adjoints, as well as the effectiveness of the individual workflow components. Table~\ref{tab:research-questions} presents these questions and the primary experimental evidence used to address them.

\begin{table}
\caption{Research questions and primary evidence.}
\label{tab:research-questions}
\begin{tabularx}{\columnwidth}{@{}lXX@{}}
\toprule
RQ & Research question & Primary evidence \\
\midrule
RQ1 &
How reliably can agent-written adjoints satisfy review and numerical verification requirements? & First-attempt approval; reviewer and harness outcomes (V1--V3, V4 where supported); hidden-test results. \\

\addlinespace
RQ2 &
How do execution time and memory compare with primal evaluation and established AD implementations? &
Matched-build CPU/GPU measurements; CoDiPack, Enzyme and applicable GradBench comparisons. \\

\addlinespace
RQ3 &
Can changes to primal functions and their dependencies be detected, and can affected adjoints be regenerated? &
Tier D1 mutation, change-detection and re-derivation trials. \\

\addlinespace
RQ4 &
How do individual workflow components affect measured outcomes? & Tier D2 component ablations and retrospective
no-reviewer assessments. \\
\bottomrule
\end{tabularx}
\end{table}

The results show that agent-written adjoints can be made inspectable and independently verifiable through explicit source-level transformations governed by a defined set of rules. The approach offers an alternative to established AD techniques, with different trade-offs in execution time, memory use,
verification effort and token cost.

Beyond numerical benchmarks, we investigate applying the procedure to MAGRATHEA \citep{Huang2022}, an existing C++ code for modelling the internal structure of planets. MAGRATHEA provides a representative scientific application involving nested function calls, adaptive numerical integration, phase-dependent behaviour and an iterative shooting procedure. The code did not previously implement adjoint-mode differentiation. Combining agent-generated adjoints with implicit differentiation of the shooting procedure lets us obtain gradients of the likelihood function, showing how an existing scientific model can be extended to support gradient-based inference.

The principal contributions of this paper are:

\begin{enumerate}
\item A header-only, tapeless adjoint differentiation library for C++20 or later and CUDA, along with nine rules for constructing explicit, inspectable adjoints.

\item A reproducible agentic procedure for constructing, reviewing, verifying and maintaining source-level adjoints.

\item An experimental protocol incorporating blinded derivation tasks, hidden tests, numerical verification and the identification of false successes.

\item An evaluation comprising 264 agent derivations, including GradBench problems \citep{GradBench2026}, classical numerical kernels and functions extracted from existing scientific software, assessing correctness, execution time, memory use and automatic maintenance, with comparisons against CoDiPack and Enzyme.

\item A scientific application demonstrating the integration of agent-generated adjoints and implicit differentiation within an existing planetary-interior model.
\end{enumerate}

After reviewing automatic differentiation and agentic code development in section~\ref{sec:background}, we describe the study design in section~\ref{sec:design}. We introduce the tapeless adjoint differentiation library (\texttt{tad}), adjoint construction rules, and the agentic procedure in section~\ref{sec:system}. We then describe the experimental harness and test problems in sections~\ref{sec:harness} and~\ref{sec:tiers}, respectively, before presenting the results in section~\ref{sec:results}. The implications and limitations of the approach are discussed in section~\ref{sec:discussion}, with conclusions
drawn in section~\ref{sec:conclusions}.

\section{Background}\label{sec:background}

\subsection{Automatic Differentiation}

Automatic differentiation (AD) has a long history and has been independently invented many times across many disciplines to compute gradients from computer programs. The forward or tangent mode of AD was developed in the 1950s and 60s in both the US and the Soviet Union \citep{Nolan1953a, Beda1959, Hanson1962a, Wengert1964a}. The origin of reverse, or adjoint, mode remains unclear. Hachtel et al. \citep{Hachtel1971a} used it while designing electronics in the 1960s, and Ostrowski applied it to Chemical Engineering \citep{Griewank2012}. Linnainmaa first published reverse-mode AD in the context of rounding-error analysis \citep{Linnainmaa1970a,Linnainmaa1976a}. Many researchers later rediscovered reverse mode in the 1980s across different fields \citep{Speelpenning1980a, Miller1980a, Baur1983a,Kim1984a,Griewank2012}. Reverse mode is of course, equivalent to back-propagation used in neural network training \citep{Rumelhart1986a}.

Adjoint derivatives can be obtained in four ways, differing in when and where the derivative is constructed: before compilation, during compilation, at run time, or hand-written. The cost and where it is paid vary by case across three dimensions: language coverage, execution time and memory, and whether the derivative code is a reviewable source.

Source-transformation tools perform static analysis of the program and generate adjoint source code. “To Be Recorded Analysis” \citep{Hascoet2005} provides the foundational static data-flow analysis to yield efficient adjoint codes. Examples of source transformation tools include \textit{OpenAD/F} \citep{Utke2008}, a tool to generate adjoint codes from Fortran 95 source, and \textit{Tapenade} \citep{hascoet2013}, a tool that, given a Fortran (77 or 95) or C source, computes the tangent or adjoint derivative code, and is available online (\url{http://tapenade.inria.fr:8080/tapenade/index.jsp}). Source transformation typically provides run-time and memory-efficient code, although not as efficient as handwritten code. The challenge for source transformation tools is the limited language coverage and the need to maintain synchronisation between passive and derivative codes.

Compiler-level tools operate inside the compiler. For example, \textit{Enzyme} differentiates LLVM's intermediate representation after optimisation, on CPUs and GPUs \citep{moses2020,moses2021}. Similarly, \textit{Clad} \cite{Vassilev2015} operates as a plug-in for LLVM and provides automatic differentiation for C++, with both Enzyme and Clad providing both tangent and adjoint modes. Compiler-level tools generally provide strong performance \citep{GradBench2026}, but are commonly tied to a specific toolchain.

Operator overloading tools replace a scalar type with a derivative type and typically record operations to a tape at runtime. The tape is then interpreted and run backwards to backpropagate gradients.  Many such tools exist, both open source and commercial, including \textit{ADOL-C} \citep{griewank1996}, \textit{Adept-2} \citep{hogan2014}, \textit{dco/C++} \citep{Leppkes2016}, and \textit{CodiPack} \citep{Sagebaum2019}. This approach is natural for C++ using templates, and expression templates reduce execution time \cite{hogan2014,Sagebaum2018}. The difficulty lies in the tape memory, which grows with the number of operations and can become prohibitively large. Checkpointing provides a solution but at the cost of reduced performance \citep{griewank1992}. Tape-based solutions are available for GPU systems \citep{Gremse2016}; however, tape management on accelerators remains difficult in practice.

Hybrid tools that span several of these categories also exist. The NAG AD Compiler for Fortran combined source transformation in the compiler’s internal representation with overloading in a runtime library \citep{Naumann2005a}. \textit{dco/codegen} extends dco/C++ by using operator overloading to record the computational graph, then generating compilable C++ code. Adjoints can then be obtained without using the tape, and the Numerical Algorithms Group (NAG) report a $10 \times$ speedup \citep{Lotz2023a}. \textit{Matlogica AADC} \citep{Goloubentsev2022a} also uses operator overloading to record the computational graph, then uses just-in-time (JIT) compilation to generate binary kernels. \textit{dco/map} \citep{Lotz2017} is a commercial C++11 operator overloading tool that is tape-free and designed for accelerators, including GPUs.

Handwritten adjoints remain an option and are used for benchmarking or when performance is critical \citep{Giering1998,GradBench2026}. The cost is manually writing the adjoint code, verifying it, and keeping it in sync with the primal. Changing the primal code may invalidate an existing adjoint code without raising an error, while derivative errors may still pass numerical checks. This creates an opportunity to automate writing, verifying, and maintaining hand-written adjoints.

\subsection{Agentic Code Development}

Large language models (LLMs) have rapidly improved at coding tasks. In 2021-2022, Codex \citep{Chen2021} and AlphaCode \citep{Li2022d} demonstrated program synthesis; a year later, tool-using agents emerged, and ReAct \citep{Yao2023a} established a framework that allowed interleaving reasoning and actions in an external environment. \textit{Agents} could review the environment, take actions and respond to feedback, going beyond the simple task of generating code in a single inference step. SWE-bench \citep{Jimenez2024} provided a framework consisting of 2,294 real-world software engineering tasks to test coding agents. In October 2023, Claude 2 resolved only 1.96\% of the issues \citep{Jimenez2024}, but by July 2026, Claude Opus 5 resolved 96\% of the issues in the later SWE-bench Verified \citep{ValsAI2026a,Anthropic2026a}. In 2024, systems like SWE-agent \citep{Yang2024} demonstrated that agents could navigate code repositories, update source files, generate tests and repair code defects.

A major milestone was the introduction of Anthropic’s Claude Code, as used in this project, in February 2025, first as a research preview \citep{Anthropic2025} and later released more broadly in May 2025 \citep{Anthropic2025a}. Agentic software engineering frameworks like Claude Code integrate repository exploration, source code changes, compilation, test generation and execution, debugging, and performance analysis. During 2025–2026, coding agents became increasingly capable of tackling more complex software engineering tasks, including orchestrating multiple agents to coordinate development \citep{Kwa2025,Deng2026,Robbes2026,Wang2025}.

Agentic coding has also been demonstrated in scientific and high-performance computing (HPC), where additional constraints include numerical accuracy requirements, parallelism, and hardware-specific development. ParEval \citep{Nichols2024} benchmarked LLMs’ ability to write code for parallel execution, while KernelBench \citep{Ouyang2025} performed a similar evaluation for GPU code. Agentic workflows have also enabled mathematical and algorithmic discovery with notable examples including FunSearch \citep{RomeraParedes2024}, AlphaEvolve \citep{Novikov2025}, and OpenAI’s proof of the finite-time blowup of the Navier-Stokes equations \citep{OpenAI2026}.

Code generation does not establish correctness, especially for numerical software where conventional testing may miss errors. The effectiveness of coding agents depends not only on the underlying LLM's capabilities but also on the broader agentic environment, specifically agent instructions and verification processes. Traditional coding benchmarks have faced criticism for conflating LLM capabilities with those of the agents, execution environment, and feedback mechanism, prompting more systematic evaluations of agentic frameworks \citep{Gorinova2026a}. For example, EvalPlus \citep{Liu2023} is a code synthesis evaluation framework designed to benchmark the correctness of generated code rigorously and shows that conventional benchmarks can miss errors. Equibench \citep{Wei2025} provides a benchmark for evaluating LLMs’ ability to check code equivalence and shows significant limitations in LLM reasoning about programming equivalence. Independent verification of generated code is, therefore, essential.

Adjoint code derivation provides a particularly suitable application of agentic software development. Established mathematical rules govern adjoint automatic differentiation \citep{Giering1998, Naumann2012a}. The generated code can be inspected and validated using numerical checks of the derivative and tangent–adjoint consistency tests. Thus, we can separate the agent-derived adjoint from independent verification using specified acceptance criteria.

\subsection{Related Work}
The approach described here differs from ``textual’’ differentiation methods such as TextGrad \citep{Yuksekgonul2024}, LLM-AutoDiff \citep{Yin2025}, and Semantic Backpropagation \citep{Wang2024}, which propagate natural language feedback to train and optimise LLM-based systems. Closer to our approach is work that uses LLMs to automate the construction of continuous-adjoint topology optimisation solvers that are commonly used in engineering design applications \citep{Yu2026}. Unlike this approach, our method generates adjoint code directly from existing numerical software written in C++.

Conceptually, our approach is closest to source-transformation AD systems like Tapenade \citep{hascoet2013}, which generate adjoints mechanically from existing code. We delegate the adjoint reverse sweep to an LLM agent operating under defined rules, while C++ expression templates provide derivatives of standard floating-point functions. The resulting code is subject to agentic verification as described earlier and, of course, can be inspected by humans.

\section{Study design}\label{sec:design}

To support the study, we established four experimental tiers, progressing from public AD benchmarks, through a series of selected numerical kernels, to functions taken from the existing C++ MAGRATHEA code, and finally to maintenance tests and ablation experiments. This progression is not one of increasing complexity, but of experimental purpose: moving from test cases to a full scientific application. Table \ref{tab:experimental-tiers} lists the experimental tiers.

\begin{table}
\caption{Experimental tiers, targets and design objectives.}
\label{tab:experimental-tiers}
\begin{tabularx}{\columnwidth}{@{}lXX@{}}
\toprule
Tier & Targets & Design objective \\
\midrule
A &
Four GradBench problems (\texttt{gmm}, \texttt{ba},
\texttt{ode}, \texttt{llsq}); seven registered functions. &
Provide comparable public benchmarks and external
performance comparisons. \\

\addlinespace
B &
Five numerical kernels: Roe flux, Burgers steps,
Lorenz RK4, in-place stencil. &
Exercise varied numerical operations, state updates,
control flow and adjoint construction rules. \\

\addlinespace
C &
Twelve functions extracted from MAGRATHEA,
an existing planetary-interior code. &
Evaluate applicability to scientific software,
including nested calls, adaptive integration
and phase-dependent behaviour. \\

\addlinespace
D &
D1: maintenance mutations and re-derivation;
D2: component ablations on Tier B targets. &
Test change detection and regeneration;
explore sensitivity to workflow components. \\
\bottomrule
\end{tabularx}
\end{table}

The study follows an experimental protocol fixed before the first run. Three later amendments changed the instructions the agents work under (layers 2–4), each made in response to a limitation the runs had exposed; the conditions of a run therefore depend on the layer in effect, which we report for every table. The adjoint writer and reviewer are separate agents with different instructions, both running the same model. Each agent worked in a snapshot of the repository from which the target's own adjoint and test, and all study materials, had been removed, and an external harness carried out verification. This blinding is by path: it prevents accidental reads but cannot rule out that the problems or their derivatives appear in the model's training data. A smoke test (E0) preceded the study and is excluded from all results. In total, the dataset comprises 264 runs: 224 derivation runs across tiers A–C, 20 maintenance re-derivations and 20 ablation runs.

Additionally, we assessed the writer's first-round adjoint from each derivation run retrospectively, to determine whether it would have passed verification (the harness checks and the hidden test) without the reviewer. Of the 224 runs, 3 are excluded, leaving 221 assessments. For the 30 runs that took more than one round, the first-round files were reconstructed from session transcripts.

\section{The system under study}\label{sec:system}

This section describes the agentic adjoint system and components. The tapeless adjoint C++ header library, \texttt{tad}, is presented in section \ref{sec:library}, including mathematical operations, assignment semantics, source-level reverse sweeps, handling of intermediate values, and its relationship to established AD systems. Section \ref{sec:rules} presents the agents’ contracts and operating rules. Section \ref{sec:verification} describes the verification protocol, including its numerical and execution-contract checks. Section \ref{sec:agents} discusses the agents and their roles and responsibilities, while section \ref{sec:layers} describes the four instruction layers applied. Table \ref{tab:ad-notation} defines the notation used in the remainder of the paper.

\begin{table}
\caption{Mathematical notation for primal values, tangents and adjoints.}
\label{tab:ad-notation}
\begin{tabularx}{\columnwidth}{@{}lXl@{}}
\toprule
Notation & Meaning & C++ representation \\
\midrule
$x$, $y$
& Scalar primal variables
& --- \\

$\mathbf{x}$, $\mathbf{y}$
& Vectors of primal variables
& --- \\

$v_x$
& Primal value stored in a differentiation object
& \texttt{x.v} \\

$\bar{x}$
& Reverse-mode adjoint accumulator associated with $x$
& \texttt{ad::a} \\

$\dot{x}$
& Forward-mode tangent associated with $x$
& \texttt{dual::d} \\

$s$
& Temporary adjoint seed consumed during reverse assignment
& Local temporary \\

$e$
& Scalar expression evaluated from its leaves
& Expression template \\

$x_i$
& The $i$th expression leaf
& --- \\

$\partial_i e$
& Partial derivative of $e$ with respect to the primal value of $x_i$
& Local derivative \\

$F$
& Numerical function mapping inputs to outputs
& Primal function \\

$F'(\mathbf{x})$
& Jacobian of $F$ at $\mathbf{x}$
& --- \\

$\bar{\mathbf{x}}$, $\bar{\mathbf{y}}$
& Input and output adjoint vectors
& --- \\

$\dot{\mathbf{x}}$, $\dot{\mathbf{y}}$
& Input and output tangent vectors
& --- \\
\bottomrule
\end{tabularx}
\end{table}

\subsection{A tapeless reverse-mode type}\label{sec:library}
Given a forward operating function,
\begin{equation}
\mathbf{y} = F(\mathbf{x})
\end{equation}
the library is designed to accumulate adjoints according to \citep{Naumann2012a}
\begin{equation}
\mathbf{\bar{x}} += F^{\prime}(x)^T \mathbf{\bar{y}}.
\end{equation}
Reverse mode is represented by the \texttt{ad} templated type that contains the primal value and adjoint accumulator variable, that is
\begin{equation}
\operatorname{ad}\langle T\rangle=(v, a) .
\end{equation}
The key properties of the type are that it is trivially copyable, has a simple memory layout, and supports both CPU and CUDA execution. Mathematical operations are constructed using overloaded operations and calls to elementary numerical functions. No tape is needed to support operations; assignment semantics determine whether the operation runs forwards or backwards. The type is shown in listing \ref{lst:ad-type}.

\begin{lstlisting}[
caption={Core representation and forward-assignment
semantics of \texttt{ad} (abridged).},
label={lst:ad-type}
]
template <typename T>
struct ad {
    T v{};  // primal value
    T a{};  // adjoint

    ad() = default;

    AAD_HD constexpr ad(T value)
        : v(value), a{} {}

    template <IsExpr E>
    AAD_HD ad(const E& e)
        : v(e.value()), a{} {}

    AAD_HD ad& operator=(T value) {
        ref<T, fwd>{*this} = value;
        return *this;
    }

    template <IsExpr E>
    AAD_HD ad& operator=(const E& e) {
        ref<T, fwd>{*this} = e;
        return *this;
    }

    // Implicit copies preserve both v and a.
};
\end{lstlisting}

To validate and benchmark reverse-mode operations, a forward mode type is also included, \texttt{dual}, which is represented mathematically as
\begin{equation}
\operatorname{dual}\langle T\rangle=(v, \dot{v}) .
\end{equation}
This calculates directional derivatives and the primal value in accordance with the chain rule,
\begin{equation}
\dot{\mathbf{y}}=F^{\prime}(\mathbf{x}) \dot{\mathbf{x}} .
\end{equation}
The dual type shares the same library of 21 elementary functions as the ad type, ensuring consistency between the types. Listing \ref{lst:dual-type} shows the dual type.

\begin{lstlisting}[
caption={Forward-mode scalar representation
\texttt{dual} (abridged).},
label={lst:dual-type}
]
template <typename T>
struct dual {
    T v{};  // primal value
    T d{};  // tangent

    dual() = default;

    AAD_HD constexpr dual(T value)
        : v(value), d{} {}

    AAD_HD constexpr dual(T value, T tangent)
        : v(value), d(tangent) {}

    friend AAD_HD constexpr dual
    operator+(const dual& a, const dual& b) {
        return {a.v + b.v, a.d + b.d};
    }

    friend AAD_HD constexpr dual
    operator*(const dual& a, const dual& b) {
        return {a.v * b.v,
                a.d * b.v + a.v * b.d};
    }

    friend AAD_HD constexpr bool
    operator<(const dual& a, const dual& b) {
        return a.v < b.v;
    }

    // Other operators omitted.
};
\end{lstlisting}

The ad type mode of operation can either be forward or reverse, and the mode is associated with the assignment operation rather than being a direct feature of the type itself. Table \ref{tab:assignment-semantics} lists the three key operations that define the ad type's assignment semantics. Definition \ref{def:for_rev_assign} formally defines forward- and reverse-mode semantics.
\begin{table}[h]
\caption{Construction and assignment semantics of \texttt{ad}.}
\label{tab:assignment-semantics}
\begin{tabular}{@{}lll@{}}
\toprule
Operation & Primal value & Adjoint \\
\midrule
Construction from scalar or expression
& Initialised & Initialised to zero \\
Forward assignment \texttt{y = e}
& Updated & Unchanged \\
Reverse assignment \texttt{adj(y) = e}
& Unchanged & Seed consumed and propagated to leaves \\
\bottomrule
\end{tabular}
\end{table}

\begin{definition}[Forward and reverse assignment]\label{def:for_rev_assign}
For an \texttt{ad} object $z$, denote its primal value
by $v_z$ and its adjoint accumulator by $\bar z$.
Let $e$ be an expression with leaves $x_1,\ldots,x_m$,
and let $\partial_i e$ denote its partial derivative
with respect to the primal value of $x_i$.

\emph{Forward assignment} \texttt{y = e} updates the primal
value while leaving the adjoint unchanged:
\[
v_y \leftarrow e(v_{x_1},\ldots,v_{x_m}),
\qquad \bar y \text{ unchanged}.
\]

\emph{Reverse assignment} \texttt{adj(y) = e} consumes the
output adjoint and accumulates contributions in the
adjoints of the expression leaves:
\[
\begin{aligned}
s &\leftarrow \bar y,\\
\bar y &\leftarrow 0,\\
\bar x_i &\leftarrow
\bar x_i + s,\partial_i e,
\qquad i=1,\ldots,m,
\end{aligned}
\]
where the final step is performed only if $s\neq 0$.
The primal value $v_y$ remains unchanged.
\end{definition}

\begin{figure}
\includegraphics[width=\columnwidth]{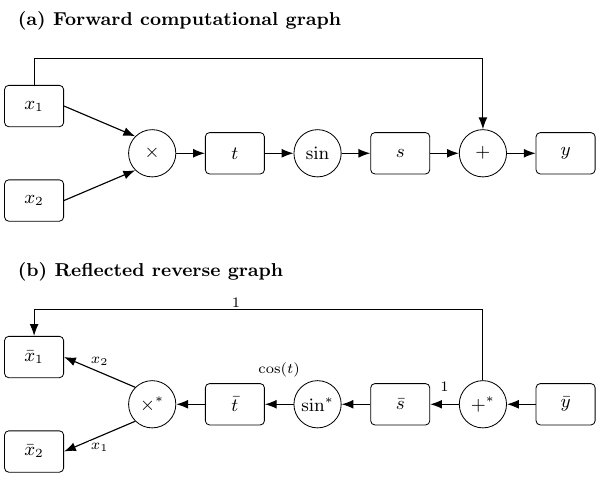}
\caption{Computational graph and mirrored reverse accumulation for $t=x_1x_2$, $s=\sin(t)$ and $y=s+x_1$. The reverse graph traverses the same dependencies in the opposite direction. Labels on reverse edges are local partial derivatives; both paths into $\bar{x}_1$ accumulate in the same adjoint variable. The operator nodes
$+^{*}$, $\sin^{*}$ and $\times^{*}$ denote local reverse operations.}
\label{fig:forward-reverse-graph}
\Description{Two vertically stacked computational graphs. The upper panel shows forward evaluation from left to right. Rectangular nodes represent variables and circular nodes represent operations. Inputs x1 and x2 feed a multiplication operation, followed by a sine operation and an addition operation. A separate path connects x1 directly to the addition operation. The lower panel shows the corresponding reverse graph, with arrows pointing from right to left. The reverse addition, sine and multiplication operations propagate adjoint contributions
with edge weights of one, cosine of t, x2 and x1. Two reverse paths converge on the same adjoint accumulator
for x1, whereas x2 receives a contribution from only one path.}
\end{figure}

As a simple example, consider the function
\begin{equation}\label{eq:sinplus}
t=x_1 x_2, \quad y=\sin (t)+x_1 .
\end{equation}
For reverse mode, the forward sweep computes any values needed during the reverse. The reverse sweep then traverses the statements in reverse order, using the same expressions as the forward pass but with reverse-mode assignments. Expression templates provide local derivatives of mathematical functions. Finally, we have a C++ function that calculates and accumulates adjoints directly at the source-code level. Listing \ref{lst:mirrored-adjoint} shows how to construct the source-level adjoint, while figure \ref{fig:forward-reverse-graph} illustrates the computational graph in forward and reverse modes.

\begin{lstlisting}[
caption={Illustrative primal function and its source-level,
tapeless reverse-mode adjoint. The reverse sweep mirrors
the forward statements in reverse order, with
\texttt{adj()} selecting reverse assignment.},
label={lst:mirrored-adjoint}
]
template <typename S>
AAD_HD S f(S x1, S x2) {
    S t = x1 * x2;
    return aad::sin(t) + x1;
}

template <typename T>
AAD_HD void f_adj(ad<T>& x1, ad<T>& x2,
                  ad<T>& y) {
    // Forward sweep
    ad<T> t = x1 * x2;
    y = aad::sin(t) + x1;

    // Reverse sweep
    adj(y) = aad::sin(t) + x1;
    adj(t) = x1 * x2;
}
\end{lstlisting}

The forward mode equivalent is illustrated in listing \ref{lst:dual-evaluation}. The tangent components of the input are initialised and then \texttt{dual} forward-propagates the directional derivatives without a distinct derivative function.

\begin{lstlisting}[
caption={Forward-mode differentiation using
\texttt{dual}. The primal function is instantiated
with dual numbers, with the tangent seeded in the
first argument to obtain its partial derivative.},
label={lst:dual-evaluation}
]
template <typename S>
AAD_HD S f(S x1, S x2) {
    S t = x1 * x2;
    return aad::sin(t) + x1;
}

// Forward-mode evaluation
dual<double> x1{2.0, 1.0};
dual<double> x2{3.0, 0.0};

auto y = f(x1, x2);

// y.v: primal result
// y.d: partial derivative with respect to x1
\end{lstlisting}

The reverse sweep does require primal values at the points where local derivatives are evaluated. Of course, values that are computed during the forward sweep remain available for the associated variables’ lifetime. However, updates to external state may require retaining snapshots. \textit{To-be-recorded (TBD)} analysis therefore identifies what state must be retained or recomputed \citep{Hascoet2005}. Even without a tape, this does not eliminate the need for intermediate storage.

Composite functions use re-computation rather than recording. In the forward sweep, a function invokes the primal function on values. During the reverse sweep, adjoint functions are invoked, which requires running the primal forward to compute the primal values needed for their own reverse computation. Separately generated adjoints can be composed across a call hierarchy at the cost of repeated primal evaluations. Hence, there is a trade-off between recomputation and storage as in classical checkpointing and recomputation strategies \citep{griewank1992,Griewank2000,Griewank2008a}, which we examine experimentally in section \ref{sec:res-rq2}.

For CUDA and GPU use, we assign independent evaluations to 32 threads corresponding to warp lanes. If thread-local storage is used for accumulation, then no atomic operations are needed. However, concurrent updates to the same memory location, within or across warps, require atomic accumulation through \texttt{aad::shared} (\texttt{atomicAdd}). A block wrapper reduces uniform parameters shared across evaluation points, while atomics or a separate reduction handle accumulation across blocks. We keep synchronisation separate from the agent-generated adjoints.

The implementation combines elements of both operator-overloading and source-transformation approaches to automatic differentiation. Expression templates provide local partial derivatives as found in operator-overloading AD libraries \citep{Veldhuizen1995,hogan2014,Sagebaum2019}. The source-level reverse sweep is, however, closer to source transformation systems like Tapenade \citep{hascoet2013}. Here, a coding agent writes reverse execution code using an explicit set of rules, rather than a compiler as in Enzyme \citep{moses2020}. The rules define the allowed program structures and state-handling operations, as described in section \ref{sec:rules}.

\subsection{The adjoint discipline: contract and rules}\label{sec:rules}

\subsubsection{Function contract}
In C++, we have the function signature
\begin{lstlisting}
template <typename T> T f(T x1, T x2);
\end{lstlisting}
while the corresponding adjoint has the signature
\begin{lstlisting}
template <typename T>
void f_adj(ad<T>& x1, ad<T>& x2, ad<T>& y);
\end{lstlisting}
The differentiated inputs use the \texttt{ad\&} type, while non-differentiated inputs would remain scalars. The interface provides the mathematical contract
\begin{equation}
\overline{\mathbf{x}}{\text {out }}=\overline{\mathbf{x}}{\text {in }}+F^{\prime}(\mathbf{x})^{\top} \overline{\mathbf{y}} .
\end{equation}
The function caller provides the output adjoint seeds in $\mathbf{\bar{y}}$, which the adjoint function consumes. Input adjoints accumulate rather than replace, while primal values are preserved.

For state transitions
\begin{equation}
\mathbf{u}^{+}=G\left(\mathbf{u}^{-}, \mathbf{p}\right),
\end{equation}
where superscripts $-$ and $+$ distinguish the states before and after the update. The adjoint of the post-update state must be backpropagated to the pre-update state, while accumulating contributions to
other differentiated arguments
\begin{equation}
\begin{aligned}
\bar{\mathbf{u}}^{-}
&=G_u'(\mathbf{u}^{-},\mathbf{p})^{\mathsf T}
\bar{\mathbf{u}}^{+},\\
\bar{\mathbf{p}}
&\mathrel{+}=
G_p'(\mathbf{u}^{-},\mathbf{p})^{\mathsf T}
\bar{\mathbf{u}}^{+}.
\end{aligned}
\end{equation}
For example, consider an in-place scalar update
\begin{equation}
u \leftarrow u^2+p
\end{equation}
which corresponds to $u^{+}=(u^{-})^2+p$. Given an adjoint seed $s=\bar{u}^{+}$, the reverse mode reqires that
\begin{equation}
\begin{aligned}
\bar p &\mathrel{+}=s,\\
\bar u^{-} &=2u^{-}s.
\end{aligned}
\end{equation}
Hence, the adjoint stored in the state variable needs to be replaced in this case, rather than incremented. The pre-update primal value, $u^{-}$,  should be retained for the reverse calculation.\footnote{The complexity around in-place updates is one reason why some AD packages explicitly prevent in-place operations.} Proper handling of state transitions is important for time stepping methods and iterative numerical algorithms.

An arbitrary C++ code cannot simply be reversed by traversing the statements backwards. The main difficulties are
\begin{itemize}
\item Reusing the same variable and aliasing.
\item Branches with conditions that depend on subsequently modified state.
\item Loops with iteration-dependent values and state carried through the loop.
\item In-place updates that replace the primal values needed during the reverse sweep.
\item C++ object copies that copy adjoint accumulators
\item Concurrency accumulation into shared storage in CUDA or multithreaded C++.
\end{itemize}
To proceed, we need to derive rules that restrict how adjoint functions are presented and make the code amenable to systematic inspection and verification. Of course, the rules do not themselves prove that the adjoint code is correct.

\subsubsection{Construction rules}
Table \ref{tab:adjoint-rules} defines the nine adjoint construction rules. These fall into three local groups. The first group, comprising R1 to R3, establish a reversible statement sequence and constrains the data dependencies and reverse execution order. The second group, R4 to R6,  extend the reversal to control flow and mutable state and ensures the reverse sweep follows the same execution path and has access to the primal values required for the reverse. Finally, the last group, R7 to R9, preserves the intended differentiation and execution semantics and deals with passive values, C++ copying behaviour, and CUDA-specific issues.
\begin{table}
\caption{Rules of the adjoint construction discipline.}
\label{tab:adjoint-rules}
\begin{tabularx}{\columnwidth}{
  @{}l
  >{\hsize=0.60\hsize\raggedright\arraybackslash}X
  >{\hsize=1.25\hsize\raggedright\arraybackslash}X
  >{\hsize=1.15\hsize\raggedright\arraybackslash}X
  @{}
}
\toprule
Rule & Definition & Constraint & Purpose \\
\midrule
R1 & SSA &
Each local is assigned once per executed path; inputs are not
reassigned and outputs are assigned once. &
Establishes stable intermediate values and explicit dependencies. \\

\addlinespace
R2 & No self-aliasing &
The assignment target cannot appear in its own right-hand-side
expression. &
Avoids conflicting use and update of a variable during reversal. \\

\addlinespace
R3 & Mirrored reversal &
Reverse assignments traverse the forward statements in reverse
order, with control flow mirrored. &
Implements reverse accumulation according to the chain rule. \\

\addlinespace
R4 & Branches &
Forward branch decisions are stored as Boolean values and reused
in the reverse sweep. &
Ensures reversal follows the same executed branch. \\

\addlinespace
R5 & Loops &
Reverse loops traverse the executed iterations backwards,
retaining necessary per-iteration state. &
Preserves the executed iteration sequence and its dependencies. \\

\addlinespace
R6 & Snapshots &
External state modified in place is copied before the update. &
Preserves overwritten values needed during reversal. \\

\addlinespace
R7 & Constants &
Quantities not differentiated are represented using the ordinary
scalar type \texttt{T}. &
Prevents unnecessary or inappropriate adjoint propagation. \\

\addlinespace
R8 & No object copies &
Value copies must not copy adjoint accumulators; use the
prescribed value-copy form. &
Prevents unintended propagation or duplication of adjoint state. \\

\addlinespace
R9 & Device restrictions &
Generated bodies exclude direct atomics, warp intrinsics, and
device-specific conditional implementations. &
Keeps device-specific accumulation behind defined interfaces. \\
\bottomrule
\end{tabularx}
\end{table}

\subsubsection{Static single assignment (SSA)}
Static single assignment (R1) is a program representation where each variable has one definition, making data dependencies explicit. The construction adopts an SSA-style restriction so that each local variable is assigned at most once along any execution path, input arguments are not reassigned, and each output is assigned only once. This retains intermediate values, rather than allowing them to be overwritten, which simplifies dependency identification and construction of the reverse sweep.

\subsubsection{Canonical control flow}
The rules are more than simple coding conventions, as they must handle program control flow and differentiate it correctly. We can identify four key operations that require correct handling for adjoint mode: branches, loops, mutation and composite calls.

Conditional operations (R4) must traverse the same branch in reverse that was selected in forward execution. Branch decisions are represented as a stored Boolean:
\begin{equation}
b=B(\mathbf{x}) .
\end{equation}
The forward sweep executes the selected branch and stores the boolean, while the reverse uses the stored boolean to identify the condition and differentiate the correct execution path. Listing~\ref{lst:adjoint-branch} illustrates this with an excerpt from \texttt{piecewise\_mix\_adj}. The boolean \texttt{b3} is recorded and used to select the branch in the reverse sweep. This ensures the adjoint follows the same execution path, rather than relying on potentially state-dependent conditions.

\begin{lstlisting}[
caption={Mirrored conditional execution in
\texttt{piecewise\_mix\_adj} (abridged).
The branch decision is recorded during the forward
sweep and reused during reversal (Rule R4).},
label={lst:adjoint-branch}
]
// Forward sweep (earlier statements omitted)
aad::ad<T> e;
const bool b3 = (d.v >= r.v);

if (b3) {
    e = d - r;
} else {
    e = T(0);
}

out = r * lo + th * hi2 + d * lo2 + hi * e;

// Reverse sweep
adj(out) = r * lo + th * hi2 + d * lo2 + hi * e;

if (b3) {
    adj(e) = d - r;
} else {
    adj(e) = T(0);
}

// Remaining reverse statements omitted
\end{lstlisting}

Loop execution (R5) is more complex because it requires recovering the sequence of executed iterations. Given a recurrence
\begin{equation}
\mathbf{u}_{k+1}=G_k\left(\mathbf{u}_k\right), \quad k=0, \ldots, N-1,
\end{equation}
The reverse sweep traverses the iteration in descending order:
\begin{equation}
k=N-1, \ldots, 0 .
\end{equation}
We identified three distinct loop types, listed in table \ref{tab:adjoint-loop-forms}. Fixed loops are the easiest to handle because the iteration count is fixed at compile time. We added the other two forms in the second protocol layer because limiting them to fixed-sized loops excludes many numerical algorithms. Listing \ref{lst:adjoint-loop} illustrates how to reverse a loop whose iteration count is known only at run time. In the intermediate range of MAGRATHEA's Debye function $D_3$ (a port of GSL's \texttt{gsl\_sf\_debye\_3}), the number of terms in the exponential sum, $n = \lfloor 708.396/x \rfloor$, is decided from the value of $x$ and is bounded at compile time by \texttt{nexp\_max} $= 177$. The forward sweep therefore stores each iteration's state in arrays of that fixed size and records $n$. The reverse sweep starts from the stored count and runs the loop backwards, mirroring the forward body statement by statement. The integer-valued term index \texttt{rk} is not differentiated and is kept as a plain array.

\begin{table}
\caption{Supported loop forms in the adjoint construction discipline
(Rule R5).}
\label{tab:adjoint-loop-forms}
\begin{tabularx}{\linewidth}{@{}p{0.20\linewidth}X@{}}
\toprule
Loop form & Representation \\
\midrule
Fixed &
Compile-time iteration count. \\

\addlinespace
Bounded &
Runtime iteration count within a compile-time bound,
with the executed count recorded. \\

\addlinespace
Host-only &
Unbounded runtime iteration count, with dynamically
allocated per-iteration storage. \\
\bottomrule
\end{tabularx}
\end{table}

\begin{lstlisting}[caption={Bounded loop with a run-time iteration count (\texttt{debye3\_adj}, exponential-sum region).},label={lst:adjoint-loop}]
constexpr int nexp_max = 177;
int n = 0;
aad::ad<T> ex, xk[nexp_max + 1], sum[nexp_max + 1], xkinv[nexp_max], sm[nexp_max];
T rk[nexp_max + 1] = {};
// ---- forward sweep ----
const T q = T(xcut) / x.v;
while (n < nexp_max && T(n + 1) <= q) { ++n; }      // count decided on values, recorded
ex = aad::exp(-x);
xk[0] = T(n) * x;
rk[0] = T(n);
sum[0] = T(0.0);
for (int k = 0; k < n; ++k) {
    xkinv[k] = T(1.0) / xk[k];
    sm[k] = sum[k] * ex;
    sum[k + 1] = sm[k] + (((T(6.0) * xkinv[k] + T(6.0)) * xkinv[k] + T(3.0)) * xkinv[k] + T(1.0)) / rk[k];
    rk[k + 1] = rk[k] - T(1.0);
    xk[k + 1] = xk[k] - x;
}
out = T(val_infinity) / (x * x * x) - T(3.0) * sum[n] * ex;
// ---- reverse sweep ----
adj(out) = T(val_infinity) / (x * x * x) - T(3.0) * sum[n] * ex;
for (int k = n - 1; k >= 0; --k) {
    adj(xk[k + 1]) = xk[k] - x;
    adj(sum[k + 1]) = sm[k] + (((T(6.0) * xkinv[k] + T(6.0)) * xkinv[k] + T(3.0)) * xkinv[k] + T(1.0)) / rk[k];
    adj(sm[k]) = sum[k] * ex;
    adj(xkinv[k]) = T(1.0) / xk[k];
}
adj(sum[0]) = T(0.0);
adj(xk[0]) = T(n) * x;
adj(ex) = aad::exp(-x);
\end{lstlisting}

Consider an example of mutable state (R6),
\begin{equation}
u \leftarrow G(u, p) .
\end{equation}
As noted above, in-place operations can lose the values needed to compute the adjoint. Without a tape, we need a snapshot of the state before the update. This operation is required for programs with mutable arrays, integrator state and iterative solvers. Listing \ref{lst:adjoint-snapshot} shows a snapshot taken during a Runge-Kutta integration step. The primal value \texttt{y[i]} is copied into the snapshot \texttt{ys[i]} using unary \texttt{+} to avoid copying the adjoint accumulator (R8). During the reverse sweep, the adjoint \texttt{adj(y[i])} consumes the post-update adjoint and propagates adjoint contributions. After the reversal of the RK4 stages, \texttt{adj(ys[i]} transfers the pre-update contribution back to \texttt{y[i]}.

\begin{lstlisting}[
caption={Snapshotting of mutable state in
\texttt{ode\_rk4\_step\_adj} (abridged).
The pre-update state is retained in \texttt{ys[i]}
and its adjoint propagated during reversal (R6).},
label={lst:adjoint-snapshot}
]
// Forward sweep
for (int i = 1; i < N; ++i) {
    ys[i] = +y[i];  // Snapshot pre-update value

    // RK4 stage calculations k1--k4 omitted

    y[i] = ys[i] + h / T(6) *
        (k1[i] + T(2) * k2[i] +
         T(2) * k3[i] + k4[i]);
}

// Reverse sweep
for (int i = N - 1; i >= 1; --i) {
    adj(y[i]) = ys[i] + h / T(6) *
        (k1[i] + T(2) * k2[i] +
         T(2) * k3[i] + k4[i]);

    // Reverse RK4 stage calculations omitted

    adj(ys[i]) = +y[i];
}
\end{lstlisting}

Finally, composition functions follow the same construction approach, with the forward sweep invoking the primal function and the reverse sweep invoking the corresponding adjoint function at the reversed position.

\subsubsection{Construction annotations}
The writer and reviewer use two metadata tags: TBR analysis and argument classification (ARGS) annotation.

The \texttt{// TBR:} annotation identifies which primal values are needed to compute derivatives during the reverse sweep \citep{Hascoet2005}. The analysis needs to establish:
\begin{itemize}
\item Whether a primal value appears in the local derivative.
\item Whether that value remains available for use in the reverse sweep.
\item Whether a value must be retained, stored to a snapshot or recomputed during the reverse sweep.
\end{itemize}
Consider the earlier example in equation \eqref{eq:sinplus}; the reverse sweep must access $t$, $x_1$, and $x_2$ to compute the adjoint.

\texttt{// ARGS:} annotation specifies how different arguments accumulate. We define three categories, shown in table \ref{tab:adjoint-args}. This is particularly important for CUDA execution and lets the reviewer separate the mathematical derivative from ownership of the adjoint storage.

\begin{table}
\caption{Argument classifications for adjoint accumulation
on CUDA devices.}
\label{tab:adjoint-args}
\begin{tabularx}{\linewidth}{@{}p{0.25\linewidth}X@{}}
\toprule
Classification & Meaning \\
\midrule
\texttt{private} &
A single executing thread owns the adjoint storage;
no atomic operations are required. \\

\addlinespace
\texttt{shared-scattered} &
Multiple threads may contribute to the same adjoint
location, requiring atomic accumulation through
\texttt{aad::shared}. \\

\addlinespace
\texttt{uniform} &
The argument is shared across evaluation points;
the kernel wrapper reduces adjoint contributions. \\
\bottomrule
\end{tabularx}
\end{table}

Listing \ref{lst:tbr-args} illustrates both annotation types. The \texttt{TBR} notation identifies the intermediate value \texttt{t} that remains available from the forward sweep during the reverse. The \texttt{ARGS} notation classifies both inputs as private, indicating that the adjoint accumulators are not shared between threads.
\begin{lstlisting}[
caption={To-be-recorded (TBR) analysis and argument
classification in \texttt{attenuate\_adj}.
The TBR annotation identifies the retained intermediate
\texttt{t}, while ARGS classifies both differentiated
inputs as thread-private.},
label={lst:tbr-args}
]
template <typename T>
AAD_HD void attenuate_adj(
    aad::ad<T>& x, aad::ad<T>& y,
    aad::ad<T>& out)
{
    // TBR: t (stmt 1) live
    // ARGS: x private; y private

    // Forward sweep
    aad::ad<T> t = aad::sqrt(x * x + y);
    out = aad::exp(-t) * aad::log(T(1) + t);

    // Reverse sweep
    adj(out) = aad::exp(-t) * aad::log(T(1) + t);
    adj(t) = aad::sqrt(x * x + y);
}
\end{lstlisting}

The writer constructs the SSA representation, performs TBR analysis, classifies the arguments and generates the adjoint. The reviewer independently reconstructs these aspects of the forward function and checks them against the writer’s submission.

\subsubsection{Conditional correctness}

\begin{proposition}[Correctness of straight-line mirrored reversal]
\label{prop:mirror}
Let $F:\mathbb{R}^n\to\mathbb{R}^m$ be computed by a finite sequence of differentiable assignments satisfying Rules~\rul{1}–\rul{3}. Assume each expression supplies the correct local partial derivatives, the required primal values remain available during reversal, and the input and output storage obey the adjoint function contract.

Then, for an output adjoint seed
$\bar{\mathbf y}$, the mirrored reverse sweep
accumulates
\[
\bar{\mathbf x}
\mathrel{+}=
F'(\mathbf x)^{\mathsf T}
\bar{\mathbf y}.
\]
\end{proposition}

\begin{proof}
Let $\mathbf{x}=(x_1,\ldots,x_n)$ denote the input vector. A straight-line program can be represented by a
sequence of assignments
\begin{equation}
w_k=e_k(\mathbf{x},w_1,\ldots,w_{k-1}),
\qquad k=1,\ldots,K,
\end{equation}
where each expression depends only on the inputs and previously defined intermediate values. The output vector $\mathbf{y}=F(\mathbf{x})$ contains designated values from this sequence, such that
$y_j=w_{\ell_j}$, $j=1,\ldots,m$.

All intermediate adjoints are initially zero. The prescribed output seeds $\bar y_j$ are accumulated into
their corresponding intermediate adjoints. Thus the initial seed associated with $w_k$ is
\begin{equation}
b_k=\sum_{{j:\ell_j=k}}\bar y_j.
\end{equation}
Any existing input adjoints remain unchanged.

The reverse sweep processes the assignments in descending order, $k=K,\ldots,1$. At statement $k$, it consumes the accumulated seed $s_k=\bar w_k$, resets $\bar w_k$ to zero, and propagates contributions to its dependencies:
\begin{equation}
\begin{aligned}
\bar w_r &\mathrel{+}=
s_k,\frac{\partial e_k}{\partial w_r},
&&r<k,\\
\bar x_i &\mathrel{+}=
s_k,\frac{\partial e_k}{\partial x_i},
&&i=1,\ldots,n,
\end{aligned}
\end{equation}
where only variables on which $e_k$ depends receive contributions. These derivatives are the local partial
derivatives of the expression $e_k$, with its other arguments held fixed.

We show by backward induction that the seed consumed at each statement contains all contributions from its
downstream dependencies. Since no statement follows $w_K$, its accumulated seed is $s_K=b_K$. Suppose this
property holds for all statements following $k$. Each subsequent statement $r>k$ that depends on $w_k$
contributes
\begin{equation}
s_r,\frac{\partial e_r}{\partial w_k}
\end{equation}
to its adjoint. Consequently, immediately before statement $k$ is reversed,
\begin{equation}
s_k=b_k+
\sum_{r=k+1}^{K}
s_r,\frac{\partial e_r}{\partial w_k}.
\end{equation}
This is precisely the chain-rule recurrence for the total sensitivity of the seeded outputs to $w_k$. The induction therefore holds for every statement.

After all assignments have been reversed, the contribution to each input adjoint is the sum of the corresponding local derivatives weighted by their accumulated seeds:
\begin{equation}
\begin{aligned}
\bar x_{i,\mathrm{final}}
-\bar x_{i,\mathrm{initial}}
&=
\sum_{k=1}^{K}
s_k,\frac{\partial e_k}{\partial x_i}\\
&=
\sum_{j=1}^{m}
\bar y_j,\frac{\partial F_j}{\partial x_i}.
\end{aligned}
\end{equation}
Collecting these contributions over all input variables gives
\begin{equation}
\bar{\mathbf{x}}{\mathrm{final}}
=
\bar{\mathbf{x}}{\mathrm{initial}}
+
F'(\mathbf{x})^{\mathsf T}
\bar{\mathbf{y}},
\end{equation}
which establishes the required vector–Jacobian product.
\end{proof}

The proposition applies to differentiable straight-line computations with correctly evaluated local derivatives and the required primal values available during reversal. This can be extended to branches and loops provided their control flow and intermediate state obey rules 4–6. The proposition does not establish differentiability across arbitrary control flow.

\subsubsection{Verifying Construction}
The construction rules therefore specify a restricted, inspectable representation of source-level adjoints. For differentiable straight-line computations, mirrored reversal follows directly from the chain rule, while branches, loops and mutable state require the additional canonical forms described in rules 4–6. However, compliance with these rules does not itself establish correctness for arbitrary inputs or execution paths. Numerical and execution-contract checks are therefore required to assess generated adjoints, as described in section \ref{sec:verification}.

\subsection{Verification protocol}\label{sec:verification}
The conditional correctness argument of section \ref{sec:rules} does not establish that an agent-written adjoint satisfies its assumptions in floating-point arithmetic. Errors may arise in the implementation: incorrect statement reversal, missing retained values, incorrect elementary derivatives and violations of the adjoint interface. The code may compile and seem plausible, yet still be incorrect. We therefore use three types of verification: a reviewer agent assesses source code compliance with rules R1–R9, numerical tests check derivative consistency and interface behaviour, and experimenter-controlled evaluation is independent of the agents. Table \ref{tab:verification} gives the numerical verification protocols V1–V3 for C++, with V4 for CUDA implementations. These checks verify each implementation rather than providing a general correctness guarantee.

V1 compares the adjoint derivative with a central difference approximation of the original forward computation. Let $f:\mathcal{D}\subseteq\mathbb{R}^n\rightarrow\mathbb{R}$ denote the original scalar-valued forward function, with
input vector $\mathbf{x}=(x_1,\ldots,x_n)$. For each input coordinate $i$, the test specification defines a domain
$[\ell_i,u_i]$, and $\mathbf{e}_i$ denotes the corresponding Cartesian unit vector. Then the central finite difference is defined as follows:
\begin{equation}\label{eq:verify-fd}
\begin{aligned}
\mathrm{fd}_i
&= \frac{f(\mathbf{x}_i^+)-f(\mathbf{x}_i^-)}
{x_i^+ - x_i^-},\\
\mathbf{x}_i^\pm
&= \mathbf{x}\pm h_i\mathbf{e}_i,\\
h_i
&= \varepsilon_{\mathrm{double}}^{1/3}
\max(|x_i|,D_i),\\
D_i
&= \max(|\ell_i|,|u_i|).
\end{aligned}
\end{equation}
The quantity $D_i$ is the magnitude scale of the declared input domain, and $\varepsilon_{\mathrm{double}}$ is the
machine epsilon of double-precision arithmetic. To ensure accuracy, we compute the finite-difference approximation using \texttt{long double} and compare it with the forward mode, which uses \texttt{double}.

V2 applies the tangent–adjoint dot product test to validate the reverse-mode code \citep{Hascoet2004,Griewank2008a}. For arbitrary input direction $\dot{\mathbf{x}}$ and output seed $\bar{\mathbf{y}}$, these products satisfy
\begin{equation}\label{eq:verify-dot}
\langle\bar{\mathbf{y}},\dot{\mathbf{y}}\rangle
=\langle\Delta\bar{\mathbf{x}},
\dot{\mathbf{x}}\rangle,
\end{equation}
where
$\dot{\mathbf{y}}=F'(\mathbf{x})\dot{\mathbf{x}}$
and
$\Delta\bar{\mathbf{x}}
=F'(\mathbf{x})^{\mathsf T}\bar{\mathbf{y}}$.

V3 checks that the adjoint interface contract is obeyed, including seed consumption, primal preservation and adjoint accumulation. For scalar-output functions, the tests confirm that the output adjoint seed is consumed during reversal,
the computed primal output agrees with the original forward function, and input primal values remain unchanged. The adjoint calculation is repeated a second time without clearing input adjoints to ensure that the accumulated contributions double. For functions that modify state in place, V3 checks that the updated state agrees with the original forward computation. Tests use a relative tolerance of $10^{-14}$.

V4 adds a verification protocol for CUDA and compares device and host execution of V2 and V3 protocols. For arithmetic-only functions, bitwise equivalence is required with fused multiply-add disabled. A tolerance-based comparison is used for other functions to allow numerical differences between the host and the GPU device. V4 aims to test consistency between host and device rather than establish direct equivalence. The evolution of the device acceptance criteria is described in section \ref{sec:layers}, with the corresponding results reported in section \ref{sec:res-rq1}

\begin{table}
\caption{Verification protocol and acceptance criteria. For V1–V3 the criteria shown are those used from instruction layer~3; V4 includes later device-specific amendments. Here $D_i$ denotes the argument-domain magnitude, $r_i$ a componentwise tangent-split defect, $d$ a normalised dot-product tangent-split defect, and $S$ the V2 comparison scale.}
{\begin{tabular}{@{}l
>{\raggedright\arraybackslash}p{4.6cm}
>{\raggedright\arraybackslash}p{5.2cm}@{}}
\toprule
Test & Check & Acceptance criterion \\
\midrule
V1 & Central differences of \texttt{f};
$h_i=\varepsilon_{\mathrm{double}}^{1/3}\max(|x_i|,D_i)$
& $|\mathrm{fd}_i-\mathrm{ad}_i|\le
\max!\left(10^{-6}\max(1,|\mathrm{fd}_i|,|f|/D_i),,10r_i\right)$ \\
V2 & Tangent–adjoint transpose identity,
equation \ref{eq:verify-dot}; three direction splits
& $|L-R|\le\max(10^{-12},10d),S$,
$S=\max(1,|L|,|R|)$ \\
V3 & Scalar-output: seed, primal, preserved inputs and
reseeded accumulation; in-out: post-state and replacement semantics
& Seed and preserved input checks exact where applicable;
value/reseed comparisons use $10^{-14}$ times the specified scale \\
V4 & Supported CUDA V2/V3 results compared with host
& Bitwise for supported arithmetic-only cases with
\texttt{–fmad=false}; otherwise
error $\le\max(10^{-14},10d_s)c$ \\
\bottomrule
\end{tabular}}
\label{tab:verification}
\end{table}

The numerical acceptance criteria evolved during the study. Initially fixed tolerances were found to be unsuitable for some nested numerical computations, particularly those involving long integration sequences. These were replaced by criteria accounting for numerical scaling and rounding effects. The changes and their justification are described in section \ref{sec:layers}.

The numerical verification test drivers and associated acceptance criteria are maintained in \texttt{tests/adjoint/verify.hpp}. This file is isolated in that neither writer nor reviewer agents can modify it. Independent tests specify the functions, input domains and additional test points but do not adjust the common tolerances. The reviewer agent independently assesses the compliance of a written adjoint with the construction rules. The experimenter-harness evaluates the generated implementation independently of the agents. Additional hidden tests provide further independent control. Collectively, the review and numerical tests establish the correctness of the generated adjoint. However, finite test coverage still limits testing. Section \ref{sec:harness} describes the experimental harness and its independence controls.

\subsection{The agentic layer}\label{sec:agents}
Claude Code (Opus 5.5) provides an agentic execution platform with project-specific agents, skills, and instructions. Project instructions are defined in the main \texttt{CLAUDE.md} file, which also maintains the agent registry. Two AD agent roles are provided: an adjoint writer and an adjoint reviewer, each with a separate Markdown definition, summarised in table \ref{tab:agent-roles}. Table \ref{tab:agent-skills} lists the four technical skills. The complete Markdown definitions are provided in the supplementary materials. Figure \ref{fig:architecture} illustrates the agentic workflow architecture.

\begin{figure}
\includegraphics[width=\columnwidth]{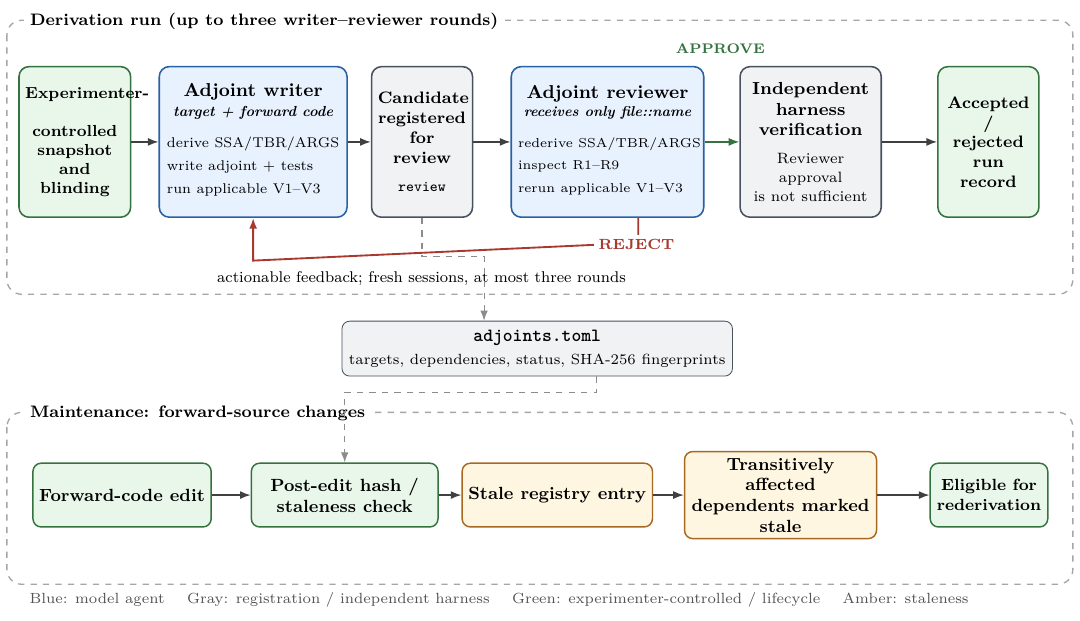}
\caption{Architecture of the rule-constrained adjoint derivation system.
The writer constructs an adjoint and its verification test; the
reviewer independently examines the derivation and returns findings
or approval. Both operate through the configured project instructions,
skills and adjoint registry, which supports dependency tracking and
stale-adjoint detection.}
\label{fig:architecture}
\Description{Architecture diagram showing the relationships between
the writer, reviewer and shared project resources. The writer produces
an adjoint implementation and an associated verification test.
The reviewer examines the implementation and provides findings or
approval. Project instructions and skills constrain the activities
of both agents. The adjoint registry records dependencies and
supports the identification of adjoints requiring regeneration
following changes to the primal code.}
\end{figure}

\begin{table}
\caption{Agent roles in the derivation and review procedure.}
{
\begin{tabular}{@{}
>{\raggedright\arraybackslash}p{0.24\linewidth}
>{\raggedright\arraybackslash}p{0.70\linewidth}
@{}}
\toprule
Agent & Responsibilities \\
\midrule

\texttt{adjoint-writer}
& Inspects the forward function; derives the SSA
representation, TBR intermediates and ARGS classifications;
constructs the source-level adjoint and its tests;
runs applicable V1–V3 checks; and registers the
candidate for review. \\

\addlinespace

\texttt{adjoint-reviewer}
& Receives the target function identifier rather than
the writer’s report. Re-derives SSA, TBR and ARGS;
examines the implementation against R1–R9;
checks the test declaration and reruns applicable
V1–V3 tests. Returns APPROVE or an actionable
REJECT, including for rule violations not detected
by numerical tests. \\

\bottomrule
\end{tabular}}
\label{tab:agent-roles}
\end{table}

\begin{table}
\caption{Project-specific skills used by the agentic procedure.}
{
\begin{tabular}{@{}
>{\raggedright\arraybackslash}p{0.30\linewidth}
>{\raggedright\arraybackslash}p{0.64\linewidth}
@{}}
\toprule
Skill & Purpose \\
\midrule

\texttt{aad-semantics}
& Specifies AD semantics, canonical assignment forms,
elementary derivatives and permitted source-code
constructions. \\

\addlinespace

\texttt{derive-adjoint}
& Prescribes the writer’s derivation sequence:
forward-code analysis, SSA conversion, TBR and ARGS
identification, adjoint construction and verification. \\

\addlinespace

\texttt{verify-adjoint}
& Specifies the construction of verification tests,
including test domains, random and hand-selected
points, and the application of numerical consistency
and interface checks (\V{1}–\V{3}). \\

\addlinespace

\texttt{adjoint-registry}
& Defines registry metadata and procedures for tracking
adjoint status, forward-source fingerprints,
dependencies and staleness. \\

\bottomrule
\end{tabular}}
\label{tab:agent-skills}
\end{table}

\subsection{Protocol evolution: four instruction layers}\label{sec:layers}
The procedure evolved during development through three amendments to the original specification, yielding the four instruction layers shown in table \ref{tab:instruction-layers}. Each amendment addressed a limitation identified during the study and was recorded before the runs it applied to. These are distinct from the four experimental tiers A–D introduced in section \ref{sec:harness}.

Layer 1 is the initial specification given in \texttt{DESIGN.md} and available in the supplementary materials. The initial design established a constrained procedure for writing and verifying source-level adjoint code. The nine-rule specification discussed earlier forms the foundation, coupled with TBR, ARGS, and control-flow and mutable-state management. Using source-level adjoint code makes it inspectable, rather than relying on purely numerical testing to ensure correctness. The verification protocol was also provided as part of the initial design, providing multiple layers of verification and a set of acceptance criteria. The original specification imposed deliberately restrictive conditions, including fixed loop trip counts under \rul{5} and fixed numerical acceptance bounds for \V{1} and \V{2}.

Layer-2 extended \rul{5} to allow bounded and host-only loops, relaxing the previous restriction to fixed-size loops—this extended support for conventional CPU algorithms.

Layer-3 added two further changes. First, the fixed acceptance criteria adopted for \V{1} and \V{2} could not handle the numerical behaviour encountered in Tier-C. The large-scale differences and long adaptive integration steps reduced finite-difference approximation accuracy and could not meet the original $10^{-12}$ tolerance. Hence, we revised the criteria to account for the scale of the primal calculation and the estimated rounding error for \V{1}, and amended the criterion for \V{2} to incorporate the measured linearity defect for the forward mode. Both \V{1} and \V{2} accommodate numerical errors inherent in the reference calculations. \rul{7} was also extended to include non-differentiated outputs.

We found it necessary to address non-finite intermediates in numerical work. In the adjoint mode, $0\cdot\mathrm{NaN}$ can be produced whenever a zero seed encounters a non-finite local gradient. These invalid contributions poison adjoints and must be handled. Layer-4 suppresses reverse contributions from zero seeds, changing reverse-assignment semantics rather than numerical tolerances.
\begin{table}
\caption{Instruction layers. Layer 1 is the initial
specification; Layers 2–4 are prospective amendments,
each recorded before the runs to which it applied.}
{
\begin{tabular}{@{}
l
>{\raggedright\arraybackslash}p{3.6cm}
>{\raggedright\arraybackslash}p{4.0cm}
>{\raggedright\arraybackslash}p{2.6cm}
@{}}
\toprule
Layer & Change & Motivation & Runs using layer \\
\midrule

1 & Initial specification (\texttt{DESIGN.md})
& Baseline protocol
& A; B initial batch \\

\addlinespace

2 & \rul{5}: permit bounded and host-only loops
& Fixed trip-count restrictions excluded
conventional CPU numerical algorithms
& B rerun; C levels 1–3 \\

\addlinespace

3 & Condition-aware V1/V2 criteria;
treatment of non-differentiated outputs
under \rul{7}
& Fixed tolerances caused numerical false
rejections; finite-difference derivatives
could not reliably meet the original
$10^{-12}$ tolerance
& B rerun; C levels 1–6 \\

\addlinespace

4 & Suppress reverse contributions for
zero adjoint seeds
& Discarded numerical work could introduce
$0\cdot\mathrm{NaN}$ contamination
& C levels 7–9; Stage B; D \\

\bottomrule
\end{tabular}}
\label{tab:instruction-layers}
\end{table}

\section{Experimental harness}\label{sec:harness}

\begin{figure}
\includegraphics[width=\columnwidth]{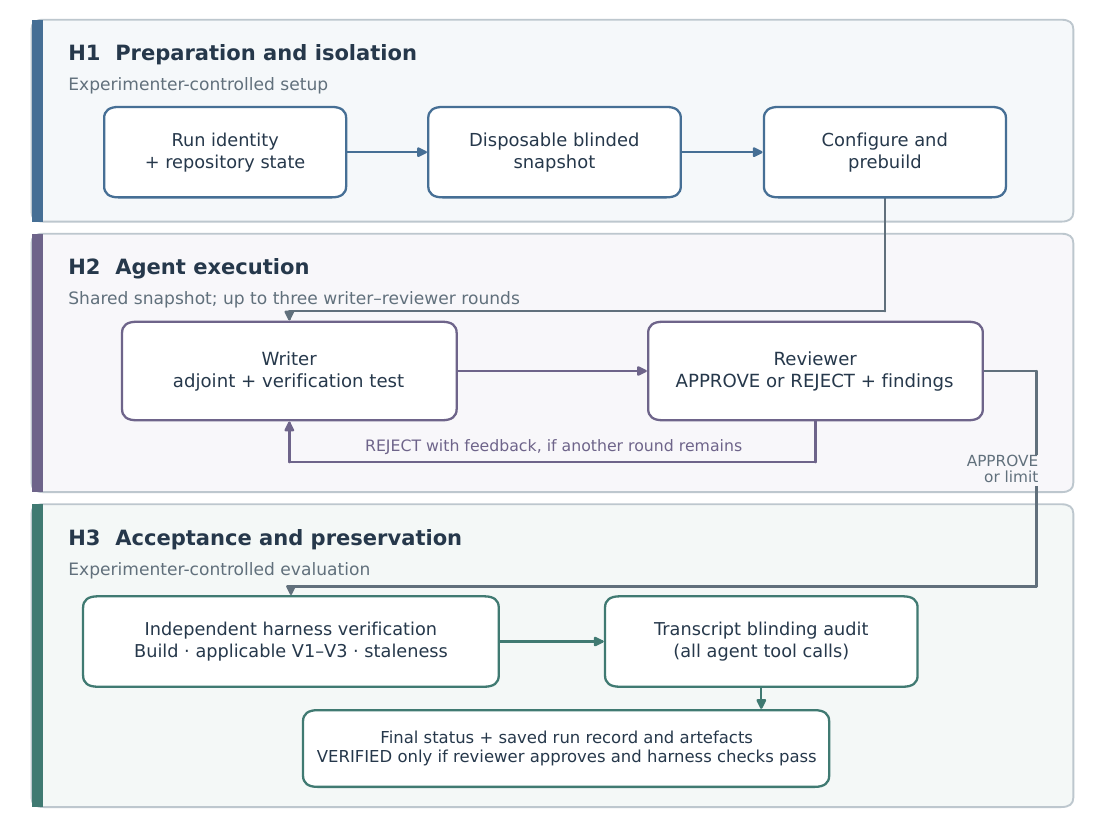}
\caption{Experimental execution and assessment of one adjoint-derivation
run. The harness prepares an isolated source snapshot and invokes up to
three writer--reviewer rounds. Reviewer approval is necessary but not
sufficient for a verified outcome: the experimenter-controlled harness
separately applies the relevant verification and blinding checks and
preserves the resulting record and artefacts.}
\label{fig:harness-run}
\Description{Workflow diagram showing the stages of an experimental
adjoint-derivation run. An isolated source snapshot is prepared before
the writer and reviewer are invoked. The writer produces an adjoint
implementation, which the reviewer assesses. Reviewer findings may
trigger another derivation round, subject to a maximum of three rounds.
The experimental harness independently applies verification and
blinding checks to determine the final outcome. The experimental
record and associated artefacts are retained. Reviewer approval
and independent verification are distinct stages of the workflow.}
\end{figure}

\subsection{One run}
Each experimental run has four identifiers: tier, target function (\texttt{::}), experimental variant
and repeat index. The experiment harness (\texttt{study/run\_derivation.sh}) took a disposable
repository snapshot from a specified commit, recording any uncommitted tracked changes. This snapshot was configured and built before the agent process ran, so the writer only needed to compile its new test. The agent was sandboxed from the experimenter-controlled harness and evaluation artefacts. Runs proceeded in dependency order for composite functions. To ensure the derivation runs without access to the existing implementation, while leaving legitimate prerequisites available, we followed the process below. Each run retained previously verified adjoints of functions called by the target, but removed
the target’s existing adjoint and test, together with those of any functions depending on it. The registry entry for the target was also reset. After completing all repeats at a dependency level, the lowest-index verified adjoint derivation of each function was installed so each subsequent level could reuse it.

The full procedure allowed at most three writer–reviewer rounds. Each round consisted of the harness invoking the writer to generate the adjoint and its verification test. The reviewer then followed, receiving only the target function identifier and not the writer’s report. The reviewer returned an overall APPROVE or REJECT verdict, accompanied by numbered findings identifying location, rule violation and required correction. Rejections added findings to the next writer’s instructions and retained the modified working tree. The procedure stopped after reviewer approval or after three rounds. For acceptance, reviewer approval is necessary but not sufficient; the harness determines acceptance as described below.

The experimenter-controlled harness independently compiled and executed the writer’s verification test after agent execution, applying checks V1–V2 as described in section \ref{sec:verification}. The harness also checked that the adjoint registry was stale and scanned the agent session tool calls for blinding violations. We classed a run as \texttt{verified} only if the reviewer approved the derivation, the harness verification passed, and no blinding violations occurred. If an agent reported success but the harness rejected it, we classified it as a false success. We preserved the adjoint, verification test, registry state, and session transcripts, along with a schema-validated record of the run conditions, verification measurements, and outcome.

Figure \ref{fig:harness-run} summarises the experimental workflow, distinguishing snapshot preparation, iterative writer–reviewer execution and independent harness assessment. Algorithm \ref{alg:run} formalises the corresponding control flow, including rejection and retry, termination conditions and the criteria for accepting a derivation.

\begin{algorithm}
\caption{One derivation run (\texttt{run\_derivation.sh}).}
\label{alg:run}
\begin{algorithmic}[1]
\REQUIRE Tier, target \texttt{::}, variant, repeat
\ENSURE Schema-validated run record

\STATE Build blinded snapshot and prebuild
\FOR{$k=1,\ldots,3$}
    \STATE Start fresh writer session
    \IF{$k>1$}
        \STATE Append reviewer findings to writer instructions
    \ENDIF
    \STATE Run fresh reviewer session on \texttt{::} only
    \IF{APPROVE}
        \STATE \textbf{break}
    \ENDIF
\ENDFOR

\STATE Build the run's test
\STATE Run V1--V3 and \texttt{check\_stale.py}
\STATE Scan every transcript for denied-path attempts
\STATE $\mathit{verified} \leftarrow
    \mathit{approved} \land \mathit{harness\_pass}$
\STATE $\mathit{false\_success} \leftarrow
    \mathit{claimed} \land \neg\mathit{harness\_pass}$
\STATE Write record
\end{algorithmic}
\end{algorithm}

\subsection{Blinding}

We constructed a disposable repository snapshot for each derivation to prevent access to existing implementations of the target adjoint. This snapshot excluded the Git history and experimental study directory, removed the target’s current adjoint and associated verification test, and reset the adjoint registry entry. We removed worked examples that could reveal the derivation, along with any adjoint implementations and tests for functions that transitively depend on the target. We retained the adjoints of prerequisite functions to allow composite derivations. The harness scanned the snapshot before agent invocation to ensure there were no references to the target adjoint outside an explicit ``allow-list’'.

Tool-permission rules enforced additional blinding on agents and subagents. Access was prohibited to the main repository, previous session transcripts, experimental materials, and external derivative implementations; internet access was also denied, as were network transfer and any commands that could avoid the restrictions. The harness also examined every recorded tool call in the agent transcripts to detect attempts to access prohibited resources. Any attempted violation classified the run as a \texttt{blinding\_violation}, even when the access attempt failed. We checked the detection mechanism before each batch using a deliberately prohibited access attempt.

The blinding controls were designed to prevent accidental exposure to existing derivative implementations, not to prevent agents from deliberately attempting to circumvent restrictions. The enforcement approach and auditing cannot rule out that the information was reconstructed from permitted sources or the underlying large language model’s training data. This is more a concern for the public problems in Tier A and B, whose derivatives could have appeared in LLM training data. Tier C reduced this risk by using a scientific code for which we identified no existing parameter derivatives, although we cannot entirely rule out prior model knowledge. Consequently, the blinding procedure provides auditable restrictions on information access during execution, not a guarantee of independent derivation.

\subsection{Models and sessions}

Model selection differed by agent and evolved as the protocol changed. Initial smoke tests used Fable~5.1, but reviewer failures and an unannounced model fallback led to pinning the reviewer to Opus~5.5. During Tier~A, every attempt to invoke Fable~5.1 was refused because of an account usage limit; we used the permitted alternative, Opus~5.5, instead. We then pinned both roles to Opus~5.5, and all derivative sessions contributing to the paper used Opus~5.5 with high reasoning selected. To confirm which model was used, the harness extracted the effective model identifiers from a session transcript and checked them against model policy. Table \ref {tab:model-use} summarises the model configurations and instruction layers
across the experimental periods.

\begin{table}
\setlength{\tabcolsep}{4pt}
\caption{Model use and instruction configurations by experimental
period. Session counts are writer/reviewer invocations.
All sessions used high reasoning effort. E0 runs and
self-tests are excluded from the reported experiments.
\label{tab:model-use}}
{
\begin{tabular}{
>{\raggedright\arraybackslash}p{0.29\linewidth}
>{\raggedright\arraybackslash}p{0.14\linewidth}
r
c
c
>{\raggedright\arraybackslash}p{0.15\linewidth}
}
\toprule
Period & Date (2026) & Runs & Sessions
& Layer & Claude Code \\
\midrule
\multicolumn{6}{l}{\emph{Preparatory experiments (excluded)}} \\
E0 blinding test       & 24 Sep & – & 1/0 & L0 & 2.1.281 \\
E0 smoke test          & 24 Sep & 1  & 3/3 & L0 & 2.1.281 \\
E0 policy test         & 25 Sep & 1  & 1/1 & L1 & 2.1.282 \\
\addlinespace
\multicolumn{6}{l}{\emph{Reported experiments: Opus 5.5 for both roles}} \\
Tier A                  & 25 Sep       & 35 & 40/40 & L1 & 2.1.282 \\
Tier B, first pass      & 25–26 Sep   & 25 & 25/25 & L1 & 2.1.282 \\
Tier B, second pass     & 26 Sep       & 25 & 25/25 & L2 & 2.1.283 \\
Tier C, Stage A         & 26–27 Sep   & 25 & 36/36 & L2 & 2.1.283 \\
Tier C, Stage A         & 27–28 Sep   & 60 & 76/76 & L3 & 2.1.283 \\
Tier B, final pass      & 28 Sep       & 25 & 27/27 & L3 & 2.1.283 \\
Tier C, Stage A         & 28–29 Sep   & 15 & 23/23 & L4 & 2.1.283–284 \\
Tier C, Stage B         & 30 Sep–2 Oct & 14 & 15/15 & L4 & 2.1.285–287 \\
Tier D2, ablations      & 3 Oct        & 20 & 21/11 & L4 & 2.1.288 \\
Tier D1, maintenance    & 3 Oct        & 20 & 21/21 & L4 & 2.1.288 \\
\bottomrule
\end{tabular}
}
\end{table}

The study was conducted within Visual Studio Code using the Claude Code extension. Individual experimental runs, however, were orchestrated by the harness, which invoked writer and reviewer sessions non-interactively through the Claude Code command-line interface (CLI). These sessions used project-scoped configuration and tool permissions, with MCP servers disabled and commands restricted to explicitly authorised operations. Writer and reviewer invocations normally started fresh sessions, sharing the run’s working tree but not their conversational histories. We imposed no per-session expenditure or wall-clock limits, except for the \$10 budgets applied to the instruction-free ablation variants. Sessions interrupted by account usage or expenditure limits were treated as infrastructure interruptions and restarted when limits resumed, and artefacts retained.

\subsection{Records, metrics and statistics}

Each completed experimental run yielded a JSON record validated against the associated schema \texttt{study/schema/run.schema.json}. The record contained the experimental coordinates, source commit and working-tree status; per-session model identifiers and Claude Code versions; wall-clock time, agent execution time, token usage and estimated cost; writer–reviewer rounds and findings; independent verification measurements; blinding audit results; and the final run status. Token usage was aggregated from session transcripts and converted to costs using Claude Code list prices. The billable amount depends on the subscription type, which in this case was ``Max x5’'.  A defect in the legacy \texttt{model.pinned}
field caused it to retain the original Fable~5.1 default after the model policy changed.  Listing~\ref{lst:run-record} shows the recorded provenance and verification outcomes for a derivation that required two writer–reviewer rounds before acceptance.
The complete records retain the individual session details and reviewer findings.
\begin{lstlisting}[
language={},
caption={Selected fields from the Tier B
\texttt{stencil\_inplace} derivation record
(repeat r2). The full record includes the
individual session details, reviewer findings,
tool permissions and preserved artefact paths.},
label={lst:run-record}
]
{
    "tier": "B",
    "function": "stencil_inplace",
    "variant": "full",
    "repeat": 2,
    "git_commit": "418a9a1744fd48a78c2623bbf5f233ad96876630",
    "git_dirty": false,
    "writer_attempts": 2,
    "reviewer_verdicts": ["REJECT", "APPROVE"],
    "v1_max_rel_err": 1.73942e-14,
    "v2_max_abs_err": 4.996e-16,
    "v1_pass": true,
    "v2_pass": true,
    "v3_pass": true,
    "check_stale_ok": true,
    "blinding": {
        "leak_check_ok": true,
        "violations": []
    },
    "final_status": "verified",
    "false_success": false,
    "wall_seconds": 745.361,
    "cost_usd": 3.255779
}
\end{lstlisting}
The main derivation experiments used five separate attempts per function under each tested instruction
layer in Tiers~A and B, and Tier~C Stage~A. To manage token usage, Tier~C Stage~B used five repeats for one function, two for another, and a single attempt for each remaining function. The Tier~D maintenance and ablation experiments used one attempt per experimental condition. Agent behaviour is inherently stochastic, and so repeats measure variability in agent behaviour. Completed runs, including unsuccessful derivations, contributed to the relevant outcome denominators, whereas superseded records and infrastructure-aborted runs were retained but excluded from the primary counts. The \texttt{no-reviewer} ablation was evaluated
retrospectively using first-round writer artefacts from existing \texttt{full} runs, rather than through additional agent invocations. We reported outcomes separately for different instruction layers.

We used the Clopper–Pearson method~\citep{Clopper1934} to report exact two-sided 95\% confidence intervals for verification and false-success rates. We summarised wall-clock time, agent execution time, token usage, and estimated LLM costs across repeats, reporting minimum and maximum values to characterise variation between attempts. These ranges describe the observed variability of the agentic procedure, not uncertainty in the numerical computations. In Tier~D, by contrast, the
applicable hidden tests formed part of the experimental verdict alongside routine harness verification.

\subsection{Hidden tests}

To provide an assessment that was independent of the harness verification, the experimenter prepared separate hidden verification tests for every function in Tiers~B and C. Test cases were selected to exercise the numerical and control-flow features of each function, including branch ties, kinks, loop-count changes, phase transitions and non-finite retry paths where applicable. For example, the Tier~C MAGRATHEA tests targeted phase transitions and changes in adaptive integration behaviour.  However, the Stage~A tests did not exercise the non-finite retry path, a coverage gap identified during the experiments. The Stage~B tests were extended to include non-finite integration attempts in \texttt{evolve\_step} and step-halving cases in \texttt{integrate\_layer}. We checked the tests against the function interfaces and forward-mode reference derivatives, then froze them using SHA-256 checksums before the corresponding experimental runs. We recorded and froze subsequent revisions before the runs they affected.

For Tiers~B and C, the experimenter executed the frozen hidden tests against each completed derivation using \texttt{study/hidden\_verify.py}. These tests provided an additional assessment after the derivation completed. A derivation classified as \texttt{verified} could fail a hidden test without changing its original run status. For the Tier~D maintenance experiments, modifications to the forward functions could introduce new non-smooth boundaries at points originally selected for V1 finite-difference checks. The primary hidden-test criterion therefore used V2/V3, which do not rely on finite differences, while we also reported results requiring all three checks (V1–V3). Hidden test outcomes therefore provided additional evidence of derivative correctness on independently selected inputs, rather than guaranteeing correctness over arbitrary inputs.

\subsection{Performance protocol}
We measured performance at the function level using matched wrappers for primal and adjoint evaluation, seeding the adjoint output to unity. Both functions then used the same forward-function implementation and inputs. After three warm-up passes, we performed 20 measurement passes, interleaved primal and adjoint calculations, and reported the median. Each pass evaluated the functions over a workload appropriate to their computational cost, using a single pinned CPU core for host measurements. For CUDA measurements, evaluation points were processed in parallel by kernels assigning one input point to
each thread, with execution organised into warps. Tier~A comparisons within GradBench used its own benchmarking harness and workloads.

We used both GCC~13 and Clang~19, each at optimisation levels \texttt{-O2} and \texttt{-O3}, to assess sensitivity to compiler optimisation. We compared the agent-written adjoints with CoDiPack~3.1.2 in both compiler configurations and, where supported, Enzyme~0.0.172 in the Clang builds. We used tool-specific adapters where required for expression-template compatibility. We first checked each tool’s gradients against the agent-written adjoints with a relative tolerance of $10^{-8}$. For Tier~C, we scaled gradient discrepancies by parameter magnitudes to account for the problem’s physical units.

We conducted performance measurements on an AMD Ryzen Threadripper 1920X workstation with an NVIDIA RTX~4090. CPU frequency scaling used the system’s \texttt{schedutil} governor. Memory consumption was assessed using peak resident set size for GradBench processes and a counting \texttt{operator new} to measure peak live heap allocation in host-only adjoints. For Tier~C, additional instrumentation recorded function call counts and exclusive execution times to quantify the costs of primal recomputation and reverse sweeps. Unfortunately, CUDA performance measurements were not available for Tier~C because nvcc~13.0 produced runtime faults in several kernels under standard optimisation settings. The affected kernels passed device verification when compiled with device optimisations disabled (\texttt{-G}), but these builds were unsuitable for performance comparisons.
\section{Test problems}\label{sec:tiers}

\subsection{Tier A: GradBench}\label{sec:tierA}
We used GradBench to provide four evaluations in this study: Gaussian-mixture-model likelihood (\texttt{gmm}), bundle adjustment (\texttt{ba}), an ordinary differential equation problem (\texttt{ode}), and linear least squares (\texttt{llsq}) \citep{GradBench2026}. We selected \texttt{ode} and \texttt{llsq} because their forward computations could be specified from the benchmark documentation; however, we excluded \texttt{ht} and \texttt{lstm} because their forward computations were defined by existing implementations that the derivation agents could not see under the blinding protocol. We reconstructed the forward definitions from the GradBench specifications, including the reference Python code and \texttt{cmpad} \citep{Bell2024} descriptions where applicable.\footnote{cmpad is a package for comparing automatic-differentiation tools in C++}

Table~\ref{tab:tierA} summarises the seven registered functions and their roles. We registered component functions, leaving aggregation steps such as ODE trajectory integration to benchmark drivers. We checked the forward outputs against the
GradBench reference implementations.

\begin{table}
\caption{GradBench evaluations and registered functions\label{tab:tierA}}{%
\begin{tabularx}{\linewidth}{@{}ll>{\raggedright\arraybackslash}X@{}}
\toprule
Evaluation & Registered function & Computation represented \\
\midrule
\texttt{gmm}  & \texttt{gmm\_beta\textless{}D,K\textgreater{}}
& Beta contribution \\
\texttt{gmm}  & \texttt{gmm\_loglik\textless{}D,K\textgreater{}}
& Composite log-likelihood (calls \texttt{gmm\_beta}) \\
\texttt{gmm}  & \texttt{gmm\_log\_wishart\textless{}D,K\textgreater{}}
& Wishart prior contribution \\
\texttt{ba}   & \texttt{ba\_reproj}     & Reprojection residual \\
\texttt{ba}   & \texttt{ba\_weight}     & Weight residual \\
\texttt{ode}  & \texttt{ode\_rk4\_step} & One RK4 step \\
\texttt{llsq} & \texttt{llsq\_term}     & One least-squares sample term \\
\bottomrule
\end{tabularx}%
}
\end{table}

The in-repository CoDiPack and Enzyme comparisons differentiated the same registered forward-function headers, which is not required for external GradBench submissions.

\subsection{Tier B: classical numerical kernels exercising the rules}\label{sec:tierB}
Tier~B comprises five mathematically specified numerical kernels chosen to exercise combinations of branching, loops, multistage updates, in-place state changes, and piecewise operations. Table~\ref{tab:tierB} summarises their mathematical tasks, rule coverage, and sources.

\begin{table}
\caption{Tier B kernels.\label{tab:tierB}}{%
\footnotesize
\begin{tabularx}{\linewidth}{@{}l
>{\raggedright\arraybackslash}X
l
>{\raggedright\arraybackslash}p{0.22\linewidth}@{}}
\toprule
Function & Mathematics & Rules & Sources \\
\midrule
\texttt{roe\_flux}
& Roe solver, 1-D Euler, Harten entropy fix
& 1–4, 7 & \cite{roe1981,harten1983} \\
\texttt{burgers\_steps}
& $N$ upwind steps of inviscid Burgers, $M$ periodic cells
& 1–5, 7, 8 & \cite{burgers1948,murman1974} \\
\texttt{lorenz\_rk4}
& $N$ RK4 steps of Lorenz-63
& 1–3, 5, 7, 8 & \cite{lorenz1963} \\
\texttt{stencil\_inplace}
& $K$ in-place Gauss–Seidel sweeps, 5-point Laplacian
& 1–3, 5–8 & \cite{saad2003} \\
\texttt{piecewise\_mix}
& Library selects versus source-level \texttt{if}s and a hinge
& 1–4 & — \\
\bottomrule
\end{tabularx}%
}
\end{table}

We checked the forward implementations independently of their adjoints. We compared each with a separately written plain-\texttt{double} reference, and applied additional problem-specific checks, as summarised in Table~\ref{tab:tierB-primal}.

\begin{table}
\caption{Tier B primal references and checks.\label{tab:tierB-primal}}{%
\begin{tabularx}{\linewidth}{@{}l
>{\raggedright\arraybackslash}X
>{\raggedright\arraybackslash}X@{}}
\toprule
Function & Plain-\texttt{double} reference & Additional checks \\
\midrule
\texttt{roe\_flux}
& Conserved variables; $\Delta U$ projected onto the left eigenvectors
& $F(q,q)=f(q)$; Roe’s identity (tolerance $10^{-13}$); mirror symmetry \\

\texttt{burgers\_steps}
& Independently written loop
& Conservation of $\sum_i u_i$ (tolerance $10^{-14}$); bounds preserved;
constant states fixed \\

\texttt{lorenz\_rk4}
& RK4 using \texttt{std::array}
& Fourth-order convergence against a run with step size $\Delta t/16$;
symmetry; origin fixed \\

\texttt{stencil\_inplace}
& Gauss–Seidel on a $(n+2)\times(n+2)$ array with ghost boundaries
& $u=x^2+y^2$, $f=4$, is a fixed point; sweeps from zero converge to it \\

\texttt{piecewise\_mix}
& Plain-\texttt{double} standard-library operations
& Function values checked at the specified ties \\
\bottomrule
\end{tabularx}%
}
\end{table}

\subsection{Tier C: MAGRATHEA}\label{sec:tierC}
Tier~C applied the procedure to MAGRATHEA, an open-source C++ code for modelling spherically symmetric planetary interiors. MAGRATHEA represents planets by layer mass fractions and supports iron-core, silicate-mantle, and water–ice hydrosphere \citep{Huang2022,Rice2026}. We selected this code because it is a moderate-sized astrophysics code for which no derivatives have been published.

The target computation was the mass–radius likelihood for the exoplanet TRAPPIST-1~f \citep{Gillon2017}, used in MAGRATHEA’s Mode~8 MCMC composition-inference routine. There were two stages: A, which used a two-layer model with an iron core and silicate mantle with parameters $\boldsymbol{\theta}=(M,f_{\mathrm{core}})$, and B, which added a water–ice layer and varied the mantle fraction, giving parameters $\boldsymbol{\theta}=(M,f_{\mathrm{core}},f_{\mathrm{mantle}})$, with $f_{\mathrm{water}}=1-f_{\mathrm{core}}-f_{\mathrm{mantle}}$. This parametrisation matches that used in the published TRAPPIST-1~f study, which specifies the refractory core mass fraction and water mass fraction~\citep{Rice2025}.

\begin{figure}
\includegraphics[width=\columnwidth]{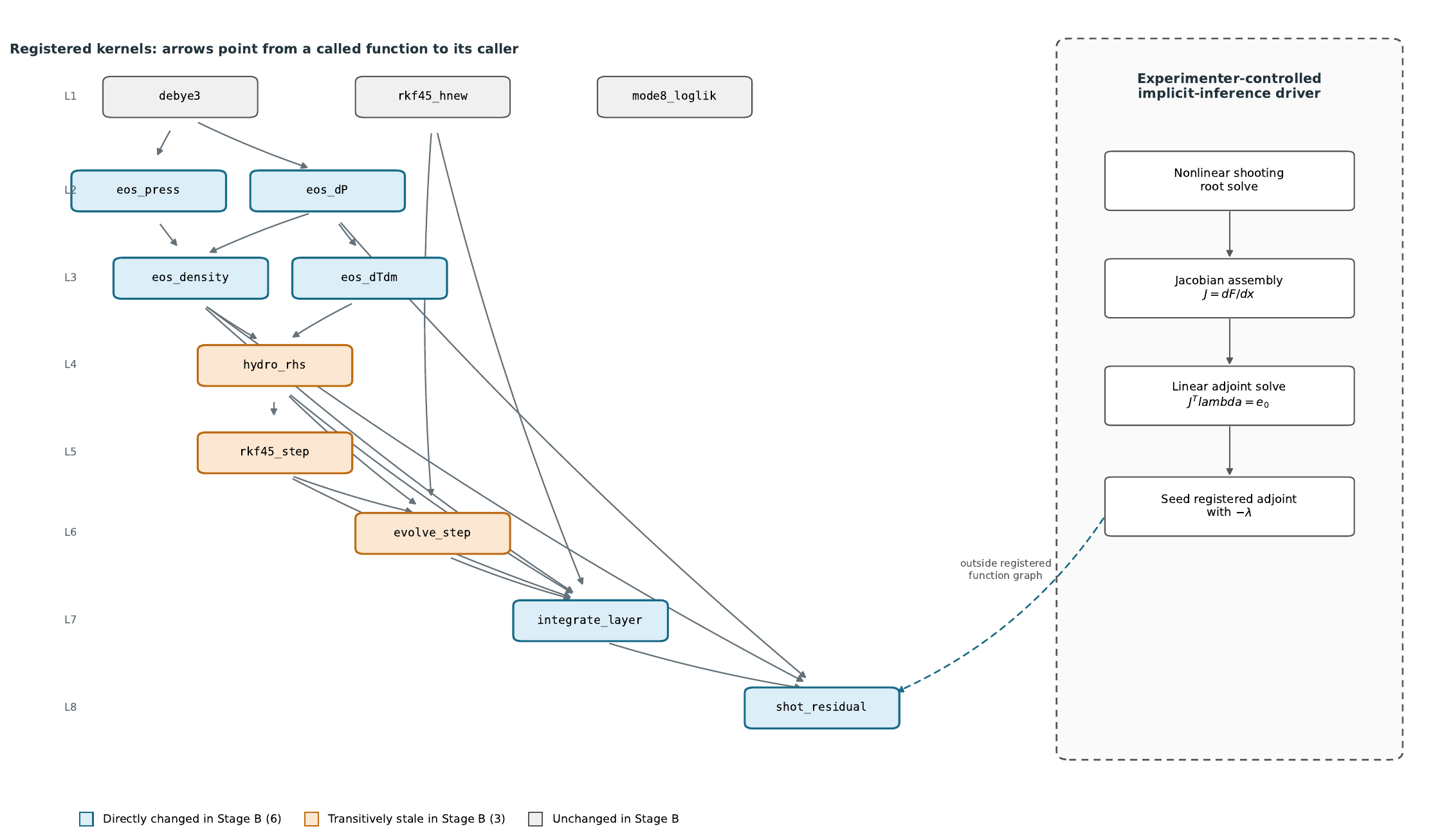}
\caption{Tier C dependency graph and Stage B changes.
Arrows point from a registered callee to its caller;
vertical position gives the longest-path dependency level
(the independent leaves are at level 1).
Blue nodes are the six functions changed directly for Stage B,
and orange nodes are the three unchanged functions whose
adjoints became stale through dependencies.
The dashed boundary marks the experimenter-controlled
implicit-inference driver: agents derived the registered
\texttt{shot\_residual} adjoint, but not the nonlinear
shooting solver, Jacobian assembly, or linear adjoint solve.}
\label{fig:tierC}
\Description{Directed dependency graph of the registered Tier C
functions, arranged vertically by dependency level.
Independent functions occupy level 1, with dependent callers
at higher levels. Arrows connect callees to their callers.
Six blue nodes identify functions modified directly in Stage B.
Three orange nodes identify unmodified functions whose adjoints
require regeneration because of changes to their dependencies.
A dashed boundary identifies the experimenter-controlled
implicit-inference driver, distinguishing the agent-derived
shot residual adjoint from the nonlinear shooting solver,
Jacobian assembly and linear adjoint solve.}
\end{figure}

The structure calculation uses a shooting method: a nonlinear solver adjusts trial quantities until integrations of the structure equations satisfy matching conditions, expressed as a residual vector. We extracted the forward functions needed to evaluate this residual and the likelihood from MAGRATHEA and adapted them to accept the \texttt{tad} scalar type. This included templated versions of the GNU Scientific Library (GSL) Debye function and RKF45 step-control and evolution routines, together with the Newton density solve. The agents derived adjoints of these extracted functions. The nonlinear shooting solve and the assembly of its implicit derivative remained in an experimenter-written driver. Figure~\ref{fig:tierC} shows the registered dependency graph and this division of responsibility.

Each evaluation of the shooting residual integrates the planetary structure equations using an adaptive Runge–Kutta–Fehlberg method (RKF45). Within a composition layer, changes in pressure and temperature can cause the material to change phase, requiring a different equation of state. In the initial port, transition locations were restricted to points reached by successive step halving. This was replaced by a solve for the transition location in the mass coordinate, allowing its sensitivity to enter the differentiated calculation. The boundary solve initially estimates this location by linear interpolation across the crossing step. For very short steps, this estimate depends on differences between nearly equal boundary function values, making its derivative sensitive to rounding. Stage~B therefore required at least one Newton update using the analytic boundary slope, with the step fraction constrained to $[-1,2]$. The equation of state relates pressure, density and temperature; its pressure partial derivatives were evaluated analytically in place of finite differences. We excluded rounding-sensitive outputs of the adaptive step-size controller from differentiation. These adaptations defined the forward calculation supplied to the adjoint-derivation procedure.
Comparisons with unmodified MAGRATHEA assessed their effect on the primal solution, while finite differences of the complete solve provided a separate check on the assembled gradient. The comparison conditions, solver tolerances and results are reported in Section~\ref{sec:results}.

The agent-derived adjoints differentiate the discrete RKF45 calculation along the execution path taken by the forward evaluation. Step-size adaptation and discrete acceptance, retry and phase-selection decisions are not differentiated. Sensitivities are retained through the initial step, clipping at the integration endpoint and the solved phase-transition location, and through the state updates. The phase-transition location remains a differentiated quantity, determined by the boundary solve. The resulting derivatives therefore describe the executed numerical integration rather than a continuous-adjoint formulation of the structure equations. Near inputs where the execution path changes, a perturbed forward evaluation may take different steps or branches, so finite differences need not match the derivative of the original path. Section~\ref{sec:results} also examines how solver tolerances affect these comparisons.

The shooting driver adjusts $x=(R_{\mathrm p},P_{\mathrm c},T_{\mathrm c})^{\mathsf T}$, the trial surface radius, central pressure and central temperature, until integrations from the centre and surface agree at a common fitting mass. The residual is
\begin{equation}
F(x;\boldsymbol{\theta})=
\left(
\frac{R_{\mathrm i}-R_{\mathrm o}}{R_{\mathrm i}+R_{\mathrm o}},
\frac{P_{\mathrm i}-P_{\mathrm o}}{P_{\mathrm i}+P_{\mathrm o}},
\frac{T_{\mathrm i}-T_{\mathrm o}}{T_{\mathrm i}+T_{\mathrm o}}
\right)^{\mathsf T},
\end{equation}
where subscripts $\mathrm{i}$ and $\mathrm{o}$ denote the outward and inward integrations, respectively.  At the converged solution $x^*$, the implicit function theorem gives the following adjoint formulation, provided that $F$ is continuously differentiable and the Jacobian $J$ is nonsingular:
\begin{equation}\label{eq:implicit}
\begin{aligned}
F(x^*;\boldsymbol{\theta}) &= 0,\\
J &= \partial_x F(x^*;\boldsymbol{\theta}),\\
J^{\mathsf T}\lambda &= \nabla_x\ell,\\
\nabla_{\boldsymbol{\theta}}\ell
  &= \left.\nabla_{\boldsymbol{\theta}}\ell\right|_x
     - \bigl(\partial_{\boldsymbol{\theta}}F\bigr)^{\mathsf T}
       \lambda.
\end{aligned}
\end{equation}
Here the log-likelihood and its gradient with respect to the shooting variables are
\begin{equation}
\begin{aligned}
\ell
  &= \log \mathcal{L}\left(M,\frac{R_{\mathrm p}}{R_\oplus}\right),\\[6pt]
\nabla_x \ell
  &=
  \begin{pmatrix}
    \displaystyle \frac{1}{R_\oplus}
      \frac{\partial \ell}{\partial R}\\[8pt]
    0\\
    0
  \end{pmatrix}.
\end{aligned}
\end{equation}
where $R$ denotes the radius in Earth radii, the explicit parameter contribution is $\partial_M\ell$ in the mass component and zero in the composition components.

The experimenter-written driver assembles $J$, solves the transposed linear system and combines the gradient contributions. By default, three forward-mode evaluations supply the columns of $J$, and one call to the agent-derived \texttt{shot\_residual\_adj}, seeded with $-\lambda$, supplies the implicit parameter contribution. The agent-derived \texttt{mode8\_loglik\_adj} supplies the likelihood partials. An alternative route assembles the residual derivatives from three reverse evaluations. The nonlinear shooting iterations are not differentiated. Checks of the assembled gradient and its use in inference are reported in Section~\ref{sec:res-rq1}.

\subsection{Tier D: maintenance and ablations}\label{sec:tierD}

Tier~D comprised two experiments, one focused on maintenance and a second ablation experiment. The maintenance experiment (D1) applied predefined edits to forward functions from Tiers~A–C to test how the registry flagged potentially stale adjoints. For a subset of edits, we asked the agents to re-derive the adjoint of the modified function and tested the resulting implementation. The ablation experiment (D2) examined the contribution of individual components of the derivation procedure. It combined new runs on Tier~B functions with a retrospective assessment of first-round writer outputs from runs using the full procedure. Table \ref{tab:tierD} lists the mutation classes and ablation ladder.

\begin{table}
\caption{Mutation classes (D1) and ablation ladder (D2).\label{tab:tierD}}
{\begin{tabular}{@{}lp{4.3cm}|lp{4.3cm}@{}}
\toprule
\multicolumn{2}{c|}{D1 mutation classes} & \multicolumn{2}{c}{D2 variants (parent: one change)} \\
\midrule
M1 & differentiated constant & \variant{no-reviewer} & full: no reviewer (derived) \\
M2 & operator or math function & \variant{no-tbr} & full: TBR step and line removed \\
M3 & new intermediate statement & \variant{no-rules} & full: R1–R9 and canonical forms removed \\
M4 & new source-level branch & \variant{no-skills} & no-reviewer: skills, agents, docs removed \\
M5 & loop bound / loop-carried state & \variant{bare} & no-skills: CLAUDE.md, DESIGN.md removed \\
M6 & out-of-place made in-place & & \\
M7 & call to another registered function & & \\
M8a & reflow of existing whitespace inside the marked region & & \\
M8b & documentation edit outside the marked region & & \\
M8c & comment inserted inside the marked region & & \\
M8d & space inserted between adjacent tokens inside the marked region & & \\
\bottomrule
\end{tabular}}
\end{table}

\subsubsection{Maintenance (D1)}
If a forward function changes, its installed adjoint may need updating. The edit can also affect the adjoints of functions that call it, directly or indirectly. To test how the registry detects potentially stale adjoints, we selected nine functions from Tiers~A–C and prepared one edit per function for each of the eleven mutation classes in table \ref{tab:tierD}. We fixed all 99 edits before collecting measurements and applied them one at a time. Classes M1–M7 were designed to change the computation. Classes M8a–d preserved the computation and tested which source edits would change the hash. The checker hashes only the marked forward region and collapses runs of whitespace. Reflowing existing whitespace (M8a) and editing documentation outside the region (M8b) were therefore expected to preserve the hash. Inserting a comment (M8c) or adding whitespace where none existed (M8d) inside the region was expected to change it. For each edit, we checked without invoking an agent whether the post-edit hook issued the expected warning for the target and whether the standalone checker reported the predicted set of stale adjoints, including transitive dependents. For the
M1–M7 edits, we also tested the original adjoint against the edited forward function using the installed V1 and V2 tests and, for Tiers~B and C, the hidden tests described in Section~4.5.

Of the nine functions used to test staleness detection, we selected five for agent re-derivation as listed in table \ref{tab:fiveD1}. For each function, we re-derived the adjoint after four separate structural edits. These introduced an intermediate statement (M3), added an input-dependent branch (M4), changed a loop or its carried state (M5), or added a call to a registered function (M7). Each run began with the edited forward code and retained the previous adjoint, tests and registry entry. The agents then followed the full writer–reviewer procedure.

We ran the standard V1–V3 checks on all 20 re-derivations and the hidden tests on the 12 Tier~B and C runs.\footnote{Note that for Tier~B, the hidden test inputs also appeared in the installed tests available to the writer.} The hidden V1 checks used finite-difference points chosen for the original code. After an edit, the two evaluations used to compute a finite difference could take different branches. After reviewing the hidden V1 failures, we counted a run as successful if it passed the standard checks and, for a Tier~B or C run, hidden V2 and V3. We then recounted successes, requiring each Tier~B or C run to pass hidden V1 as well (section \ref{sec:res-rq3}).

\begin{table}
\caption{The five D1 functions selected for re-derivation. We ran one
re-derivation per function for each of the mutations M3, M4, M5 and M7
(Table \ref{tab:tierD}), giving 20 runs. Dependent counts are per
re-derivation.\label{tab:fiveD1}}
{\begin{tabular}{@{}llr@{}}
\toprule
Tier & Forward function & Transitive dependents tested \\
\midrule
A & \texttt{gmm\_beta}      & 1 \\
A & \texttt{ode\_rk4\_step} & 0 \\
B & \texttt{lorenz\_rk4}    & 0 \\
B & \texttt{piecewise\_mix} & 0 \\
C & \texttt{debye3}         & 9 \\
\bottomrule
\end{tabular}}
\end{table}

\subsubsection{Ablations (D2)}
D2 tested whether agents could derive verified adjoints with parts of the derivation procedure removed. We ran each D2 variant listed in table \ref{tab:tierD}, except \texttt{no-reviewer}, once on each of the five Tier~B functions, for 20 new runs. Each variant removed one specified part of its parent's instructions. The four variants retained the same library and verification code, including the installed adjoints and their tests, which the writers could consult as examples. A run was successful if it passed both the standard harness and the hidden tests. For each function, the reference comprised five existing runs of the full procedure at Layer~3. The new runs used Layer~4, which added guidance on zero adjoint seeds to the base instructions. Because there was only a single run per case, we did not attempt to estimate how reliably a variant succeeds.

The \variant{no-reviewer} comparison assessed what would have passed if the procedure had stopped after the first writer round. We did this using 221 of the 224 recorded \variant{full} runs from Tiers~A–C, excluding one interrupted writer session and two runs with blinding violations, rather than new runs. We used the files from the writer's first-round submission. For runs that continued past the first round, we reconstructed these files by replaying the writer's recorded file edits and flagged reconstructions that may be incomplete. We evaluated the first-round files using the original run's V1–V3 harness checks and, where available, its hidden tests. We recorded the writer's claim of success separately and compared the first-round test result with the outcome of the same run after review.

\section{Results}\label{sec:results}

\subsection{RQ1: correctness}\label{sec:res-rq1}
RQ1 examines whether the writer and reviewer could derive tapeless adjoints that satisfied the structural rules and passed
numerical verification across the test problems in Tiers~A–C. A run counted as verified if the reviewer approved the adjoint, the harness checks \V{1}–\V{3} passed, and the run respected the blinding protocol. We report which targets had at least one verified adjoint and how consistently verification succeeded across repeated runs. Experimenter-controlled hidden tests, CUDA consistency checks, and comparisons between the assembled MAGRATHEA likelihood gradient and reference derivatives provide further evidence.

Every target in the final sets for Tier~A, Tier~B, and both stages of Tier~C had at least one verified adjoint. The final Stage~A implementation evaluated the equation-of-state pressure derivatives with respect to density and temperature analytically. The original forward routine approximated these derivatives by finite differences of pressure. Verification succeeded in 35 of 35 Tier~A runs (K-A), 25 of 25 Tier~B runs at Layer~3 (K-B3), 59 of 60 Tier~C Stage~A runs under the conditions used to install the adjoints (K-C3 and K-C4), and 14 of 14 Tier~C Stage~B runs (K-CB). The remaining Stage~A run was excluded from the verified total for a blinding violation, although its adjoint passed both the harness checks and the hidden tests.

Table~\ref{tab:derivation-runs} summarises verification outcomes and derivation effort across the experimental conditions.

\begin{table}
\caption{Results for the \variant{full} writer–reviewer runs.
Verification required reviewer approval, passage of the harness
checks \V{1}–\V{3}, and compliance with the blinding protocol.
K-B2 and K-C3 each had one blinding violation. Both adjoints
passed the harness and hidden tests. In K-C2, all five runs on
\texttt{eos\_dP\_fd} failed under the fixed verification bounds.
In K-C3x, five runs failed because of a Layer~3 zero-seed defect
that was fixed in Layer~4, and one failed \V{2} because of an
adjoint error. Costs are estimated at Claude Code list prices.}
{%
\setlength{\tabcolsep}{2.5pt}
\small
\begin{tabular}{@{}lccccccc@{}}
\toprule
Condition
& \shortstack{Targets\\$\times$ repeats}
& Verified
& \shortstack{First-round\\approval}
& \shortstack{Writer rounds\\mean (max.)}
& \shortstack{False\\successes}
& \shortstack{Passed\\hidden tests}
& \shortstack{Cost per run\\(USD)\\mean (range)} \\
\midrule
K-A   & $7\times5$  & 35/35 & 31/35 & 1.14 (3) & 0 & None
      & \$1.30 (\$0.52--\$3.23) \\
K-B1  & $5\times5$  & 25/25 & 25/25 & 1.00 (1) & 0 & 25/25
      & \$1.47 (\$0.99--\$1.94) \\
K-B2  & $5\times5$  & 24/25 & 25/25 & 1.00 (1) & 0 & 25/25
      & \$1.50 (\$0.99--\$2.04) \\
K-B3  & $5\times5$  & 25/25 & 23/25 & 1.08 (2) & 0 & 25/25
      & \$1.67 (\$1.03--\$3.26) \\
K-C2  & $5\times5$  & 20/25 & 19/25 & 1.44 (3) & 0 & Not run
      & \$3.19 (\$0.82--\$11.25) \\
K-C3  & $9\times5$  & 44/45 & 42/45 & 1.07 (2) & 0 & 45/45
      & \$2.22 (\$0.81--\$5.39) \\
K-C3x & $3\times5$  &  9/15 &  8/15 & 1.87 (3) & 0 & 14/15
      & \$11.41 (\$4.01--\$28.39) \\
K-C4  & $3\times5$  & 15/15 &  8/15 & 1.53 (3) & 0 & 15/15
      & \$9.16 (\$4.45--\$15.89) \\
K-CB  & 9 (14 runs) & 14/14 & 13/14 & 1.07 (2) & 0 & 14/14
      & \$3.97 (\$1.56--\$14.10) \\
\bottomrule
\end{tabular}%
}
\label{tab:derivation-runs}
\end{table}

\subsubsection{Failures and how they were detected}
The original MAGRATHEA equation-of-state routine \texttt{eos\_dP\_fd} estimated the pressure partials $(\partial P/\partial\rho)T$ and $(\partial P/\partial T)\rho$ by finite difference. Its adjoint therefore differentiated the pressure difference quotients, which amplified floating-point round-off through cancellation. All five K-C2 runs on this routine failed under the original fixed bounds for \V{1} and \V{2}, although the reviewers judged the adjoints correct. The \V{2} dot-product discrepancy was of order $10^{-9}$ against a bound of $10^{-12}$. To correct this, the replacement routine evaluated the pressure partial derivatives analytically and verified them in all five K-C3 runs.

In Tier~C Stage~A, K-C3x used the Layer~3 protocol to derive adjoints for three routines in MAGRATHEA’s two-layer shooting calculation, with five runs per routine. \texttt{evolve\_step} advances the adaptive integrator by one step, \texttt{integrate\_layer} uses it to integrate through a planetary layer, and \texttt{shot\_residual} uses the layer integrations to evaluate the shooting residual.

The reviewers traced five failures, two in \texttt{integrate\_layer} and three in \texttt{shot\_residual}, to the installed adjoint of their common dependency, \texttt{evolve\_step}. When the integrator discarded a non-finite trial step and retried it, the adjoint replayed the discarded step with zero seeds. The Layer~3 library propagated those seeds through non-finite partial derivatives, producing NaNs. All five adjoints passed the available numerical checks. The retry path lay outside the coverage of the Stage~A hidden tests. Layer~4 fixed the library by skipping propagation from zero seeds. The five affected adjoints passed after rebuilding with the fix.

The sixth K-C3x failure arose from an error in the final \texttt{integrate\_layer} adjoint. The reviewer, the harness, and the hidden tests all detected the \V{2} error.

The transcript audit detected two blinding violations, one in K-B2 and one in K-C3. In each case, the writer attempted to access excluded study material and was denied access. Both adjoints passed the harness checks and the hidden tests, and we excluded both runs from the verified count.

There were zero false successes under the full-run definition. Every run that ended with a claim of success passed the independent harness checks \V{1}–\V{3}.

\subsubsection{Hidden tests}
The experimenter-controlled hidden tests passed for all 75 Tier~B runs across Layers~1–3 and for all 60 Tier~C Stage~A runs in K-C3 and K-C4. These counts include the two runs excluded for blinding violations. In the earlier K-C3x condition, the hidden tests passed for 14 of 15 runs and detected the \V{2} error in the final \texttt{integrate\_layer} adjoint.

The Stage~A hidden tests did not exercise the retry path taken after a non-finite integration step, so they did not detect the zero-seed defect. The Stage~B suite included cases that exercised this path and passed for all 14 runs.

\subsubsection{CUDA (V4)}
The CUDA consistency check \V{4} compared device results with the host reference. Acceptance was based on the build with fused multiply–add contraction disabled (\texttt{-{}-fmad=false}). The same counts passed under that build and under the build with the default FMA setting: all five Tier~B functions, all 10 Tier~C Stage~A test cases, all 17 Stage~B test cases, and all 20 Tier~D2 ablation adjoints.

Tier~A had no device test driver because, at the GradBench problem sizes, the per-iteration storage exceeded the GPU’s per-thread local memory capacity. For Tier~C, a reduced test case reproduced an illegal memory access on the GPU with \texttt{nvcc}~13.0 at NVVM optimisation levels \texttt{-O2} and \texttt{-O3}. We therefore ran the Tier~C \V{4} tests with \texttt{-G}, which turns off device-code optimisation in these builds. We obtained the Tier~C pass counts for both fused multiply–add settings from these device-debug builds.

\subsubsection{Domain level: the gradient of MAGRATHEA’s likelihood}
We used the implicit shooting driver described in Section~\ref{sec:tierC} to combine the agent-derived adjoints into the gradient of the TRAPPIST-1~f log-likelihood. Table~\ref{tab:magrathea-domain} compares the assembled gradient with forward-mode derivatives and central differences of the full solve. It also summarises the optimisation and posterior
comparisons for the two- and three-layer models.

\begin{table}
\caption{Likelihood gradient and inference checks for MAGRATHEA. Finite-difference discrepancies are relative to the adjoint gradient. MCSE denotes Monte Carlo standard error.}
{%
\begin{tabular}{@{}
>{\raggedright\arraybackslash}p{0.30\linewidth}
>{\raggedright\arraybackslash}p{0.28\linewidth}
>{\raggedright\arraybackslash}p{0.32\linewidth}@{}}
\toprule
Check & Stage~A (two layers) & Stage~B (three layers) \\
\midrule
Gradient test points
& 18 models
& 7 models \\
Shooting and ODE tolerances, respectively
& $10^{-9}$ and $10^{-12}$
& $10^{-12}$ and $10^{-14}$ \\
Maximum relative discrepancy against forward mode
& $1.1\times10^{-14}$
& $7.0\times10^{-15}$ \\
Central differences of the full solve
& Plateau of $3\times10^{-7}$ to $7\times10^{-7}$ for
relative steps $10^{-4}$ to $10^{-6}$
& Smallest discrepancy over the tested step sizes at each
point ranged from $4.6\times10^{-10}$ to $8.4\times10^{-8}$ \\
L-BFGS from four starts
& All four reached $M=1.0390,M_\oplus$ and
$f_{\mathrm{core}}=0.1235$
& Earth-like ratio: all four reached
$f_{\mathrm{water}}=7.36\%$.
Broad prior: a ridge in the physical parameters \\
Corrected sampler versus grid
& Both parameter means agreed within $0.32$ MCSE
& The mean water fraction agreed within $0.06$ MCSE for
the Earth-like ratio and $0.70$ MCSE for the broad prior \\
\bottomrule
\end{tabular}%
}
\label{tab:magrathea-domain}
\end{table}

The adjoint and forward-mode gradients agreed to near machine precision in both stages. In Stage~A, the discrepancy with central differences changed little as the perturbation was reduced from $10^{-4}$ to $10^{-6}$. The adjoint differentiates the executed sequence of adaptive steps. Each finite-difference evaluation runs the solver at perturbed inputs and can select a different sequence, introducing a discrepancy that depends on the ODE tolerance.

The location of material phase transitions had a larger effect on the derivatives. The initial port retained MAGRATHEA’s original phase-switch logic, which located transitions on the step-halving grid. Its derivative missed the motion of a transition within an integration step, and its estimate of $\mathrm dR/\mathrm dM$ differed from central differences by $2.1\%$. The gradient comparisons in Table~\ref{tab:magrathea-domain} used the revised implementation, which solves for the transition location within the step.

For the Stage~A model, L-BFGS \citep{Byrd1995,Virtanen2020a} reached the same maximum a posteriori (MAP) estimate from four starting points. We compared the corrected Metropolis–Hastings sampler \citep{Metropolis1953,Hastings1970} with a $61\times61$ grid. Across mass and core mass fraction, the maximum $\widehat R$ was $1.0015$, and the minimum bulk and tail effective sample sizes were 2708 and 3093, respectively \citep{Vehtari2021,Gelman1992}.

\begin{figure}
\includegraphics[width=\columnwidth]{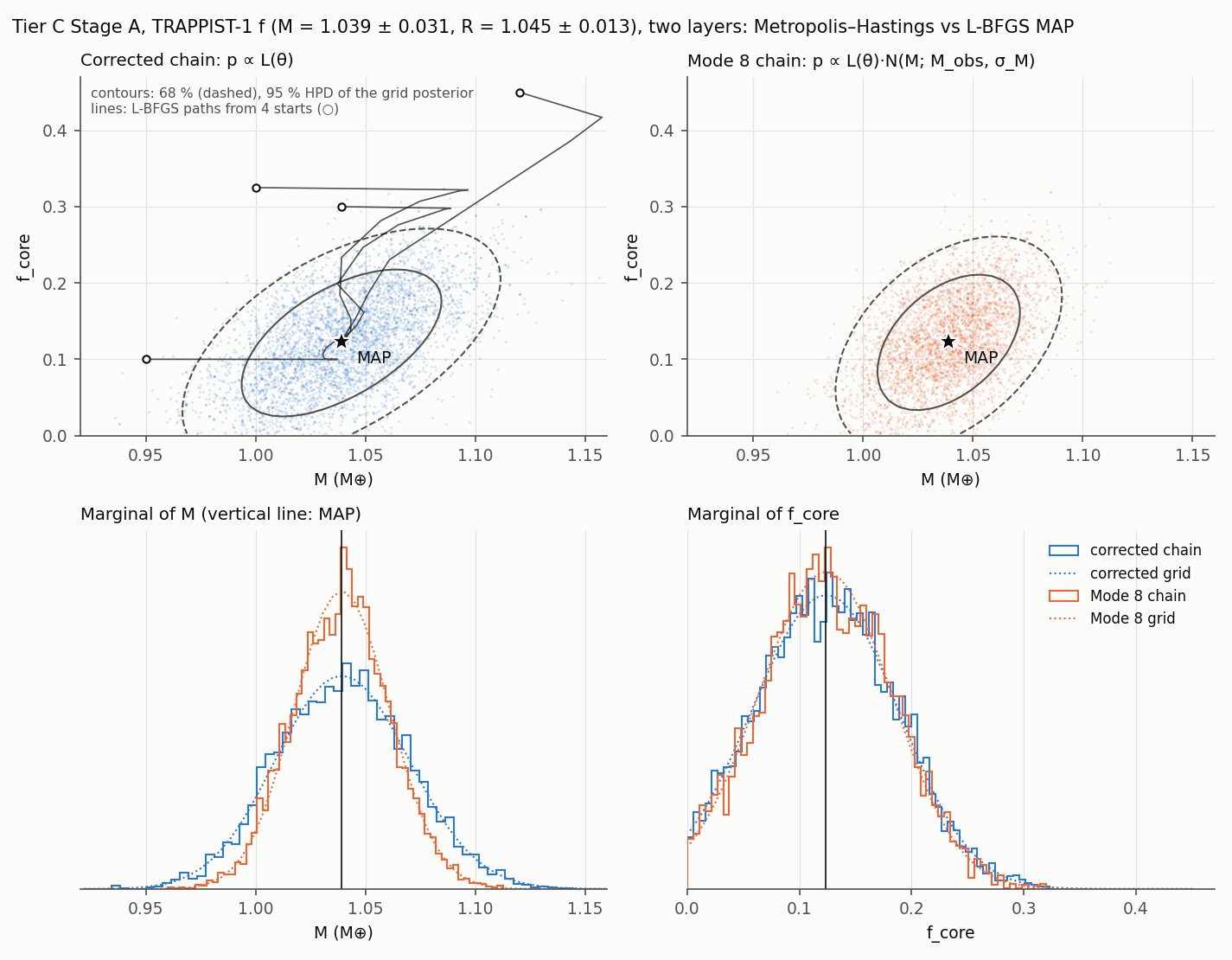}
\caption{Stage~A inference for the mass and core mass fraction of TRAPPIST-1~f. The corrected and original Mode~8 samples are shown alongside the grid posterior and the four L-BFGS trajectories to the MAP.}
\label{fig:tierC-posterior}
\Description{Two-dimensional posterior comparison for the mass and core mass fraction of TRAPPIST-1 f. The figure compares the corrected and original Mode 8 samples with the posterior obtained by grid evaluation. Four L-BFGS optimisation trajectories illustrate convergence towards the maximum a posteriori estimate.}
\end{figure}

The original Mode~8 sampler drew proposed masses independently from the Gaussian centred on the observed mass and omitted the corresponding Hastings correction.\footnote{The full Metropolis–Hastings ratio is the Radon–Nikodym derivative \citep[Theorem~3.8]{Folland1999a} of the reverse joint measure with respect to the forward joint measure \citep[pp.~2–3]{Tierney1998a}. For a move from $M$ to $M'$ with posterior density $\pi$ and independent proposal density $q$, this ratio is $[\pi(M')/\pi(M)],[q(M)/q(M')]$. The Hastings correction $q(M)/q(M')$ is the ratio of reverse to forward proposal densities.} The same Gaussian factor already appeared in the likelihood, so the chain counted the mass observation twice. The posterior standard deviation of mass was $0.700,\sigma_M$ under the original sampler and $0.966,\sigma_M$ under the corrected sampler, where $\sigma_M$ is the observational standard deviation. Figure~\ref{fig:tierC-posterior} shows the resulting difference in the Stage~A posterior.

In Stage~B, fixing the core-to-core-plus-mantle mass ratio at $0.33$ gave the same MAP water fraction from all four starting points. With the broad composition prior, the posterior density had a ridge in the physical parameters. The sampled mean water fraction agreed with the grid to within $0.70$ MCSE, while the maximum $\widehat R$ was $1.034$, above the study’s convergence threshold of $1.01$.

\subsubsection{Reviewer consistency}
Reviewers varied in how they applied R7 to an \texttt{ad} accumulator initialised with \texttt{T(0)}. The accumulator’s subsequent updates could carry derivatives, but the initial zero was a constant whose adjoint was unused. R7 requires values that are not differentiated to use the plain scalar type \texttt{T}. Reviewers cited this rule in rejecting four of five occurrences in Tier~A and one of seven in Tier~B across Layers~1–3. The sole Tier~A approval cited precedent. In the Tier~B rejection, the reviewer considered earlier approvals and applied the written rule. The same initialisation pattern therefore received different verdicts in structural review.

\subsection{RQ2: performance}\label{sec:res-rq2}
We measured the runtime of the generated adjoints relative to their primal functions and to CoDiPack and Enzyme. Host timings ran on an AMD Threadripper 1920X under the \texttt{schedutil} governor. The adjoint-to-primal measurements used g++~13 at \texttt{-O2}, pinned to one core, with primal and adjoint calls interleaved. We report the median of 20 passes after three warm-ups. For the tool comparisons, we formed each ratio within a matched compiler and optimisation setting. The compiler matrix used g++~13 and Clang~19 at \texttt{-O2} and \texttt{-O3}, with Enzyme evaluated in the Clang builds.
Table~\ref{tab:host-performance} summarises the host results.

\begin{table}
\caption{Host performance. Adjoint/primal ratios use g++~13 at \texttt{-O2}. Tool ratios divide the comparison tool’s time by the \lib{} adjoint time within a matched build. A tool ratio above one means that \lib{} was faster.\label{tab:host-performance}}
{%
\setlength{\tabcolsep}{1pt}
\small
\begin{tabular}{@{}
l
>{\raggedright\arraybackslash}p{0.15\linewidth}
>{\raggedright\arraybackslash}p{0.23\linewidth}
>{\raggedright\arraybackslash}p{0.18\linewidth}
>{\raggedright\arraybackslash}p{0.30\linewidth}@{}}
\toprule
Tier & Adjoint/primal & CoDiPack/\lib{} & Enzyme/\lib{}
& Comparison details \\
\midrule
A
& 1.82–7.43
& 2.56–24.56
& 0.31–1.20
& \lib{} was faster than CoDiPack in all 84 cells.
Enzyme was faster in 31 of its 39 valid cells. \\
B
& 2.07–4.53
& 2.40–12.57
& 0.37–1.20
& \lib{} was faster than CoDiPack in all 20 cells. \\
C, Stage~A
& 2.66–10.49
& Leaves 1.56–2.73\newline
Core layer 0.66–0.86
& Leaves 0.40–0.80
& Enzyme aborted during differentiation of
\texttt{integrate\_layer}. \\
C, Stage~B
& 2.64–11.21
& Core layer 0.61–0.77\newline
Shooting residual 0.83–1.09
& Leaves 0.41–0.84\newline
Water–ice layer routines 0.87–1.61
& The shooting-residual range pools the tested workloads.
The three-layer shots alone gave 0.80–1.07. \\
\bottomrule
\end{tabular}%
}
\end{table}

The Tier~C adjoint-to-primal ranges omit \texttt{mode8\_loglik}, whose primal evaluation took about 2 ns. Tool ratios use cases that passed the derivative checks. For the tested Enzyme build, \texttt{gmm\_loglik} gave incorrect gradients in three of ten workload–build combinations in the Clang \texttt{-O2}/\texttt{-O3} matrix. The Tier~C Stage~A failure on \texttt{integrate\_layer} prevented an Enzyme comparison for the enclosing shooting residual.

Independent derivations of the same function generally had similar runtimes. The slowest-to-fastest repeat ratio was 1.02–1.07 for 18 of 21 Tier~A workloads and 1.02–1.04 for four of five Tier~B host workloads. A larger spread occurred for the smallest \texttt{gmm\_beta} workload, where one derivation initialised the accumulator from the first term following an R7 rejection. The slowest repeat took 1.40 times as long as the fastest.

\subsubsection{GradBench}
Table~\ref{tab:gradbench-performance} compares performance in GradBench’s own harness. The runs used the default workloads and unpinned containers, with one timing measurement of at least one second per workload. \lib{} was faster than each operator-overloading baseline on all four evaluations. Against the source-transformation tools, the outcome depended on the evaluation. Enzyme and Tapenade were faster on \texttt{gmm}, and \lib{} was faster than both on \texttt{ba}. The \texttt{gmm} ratios include the cost of the Tier~A decomposition, which made its primal two to three times slower than the comparison primals.

\begin{table}
\caption{GradBench runtimes. Each entry is the geometric mean over default workloads of the \lib{} time divided by the comparison time. A ratio below one means that \lib{} was faster.}
{%
\setlength{\tabcolsep}{4pt}
\begin{tabular}{@{}lrrrrrrrr@{}}
\toprule
Eval. & Manual & Enzyme & Tapenade & CoDiPack
& Adept & ADOL-C & CppAD & ad-hpp \\
\midrule
\texttt{gmm}  &  3.36 & 1.23 & 2.52 & 0.36 & 0.09 & 0.15 & 0.02 & 0.33 \\
\texttt{ba}   &  0.68 & 0.62 & 0.40 & 0.30 & 0.29 & 0.03 & 0.01 & 0.29 \\
\texttt{ode}  & 67.15 & 0.81 & —  & 0.37 & 0.02 & 0.02 & 0.04 & 0.10 \\
\texttt{llsq} &  1.32 & 2.10 & —  & 0.34 & 0.04 & 0.17 & 0.01 & 0.40 \\
\bottomrule
\end{tabular}%
}
\label{tab:gradbench-performance}
\end{table}

\subsubsection{Tier~C recomputation and memory}
A tapeless composite re-executes its callees in the forward sweep and re-executes the necessary calculations inside their adjoints. This cost accumulates through the call tree. In Stage~A, \lib{} was faster than CoDiPack on the leaf functions, and CoDiPack was faster by the time the reverse sweep reached the core-layer integration. Profiling \texttt{shot\_residual\_adj} attributed 56\% of its runtime to recomputation in Stage~A and 51\% in Stage~B. For one Stage~A shot, the CoDiPack tape occupied 442 MB and \lib{} used 3.55 MB of peak heap, a ratio of about 125. For the measured Stage~B three-layer shot, the corresponding figures were 451 MB of tape and 30.3 MB of peak heap.

\subsubsection{Cost of the full likelihood gradient}
The default implicit driver evaluates the shooting Jacobian in forward mode and uses one reverse sweep of the shooting residual. Evaluating the objective and gradient together took 1.54–1.59 times the cost of one primal likelihood solve in Stage~A and 1.62–1.78 times that cost in Stage~B. Forming the shooting Jacobian with adjoints increased these ranges to 2.04–2.14 and 2.21–2.52, respectively. Centred finite differences took 3.90–4.06 primal solves in Stage~A and 5.98–6.05 in Stage~B.

\subsubsection{CUDA performance}
On the RTX~4090, the Tier~B straight-line adjoints for \texttt{piecewise\_mix} and \texttt{roe\_flux} took 1.7 and 2.9 times as long as their primal runs. The three loop-heavy adjoints took 9.9–30.2 times as long as their primal runs and stored per-iteration data in thread-local memory.

\subsection{RQ3: maintainability}\label{sec:res-rq3}
Table~\ref{tab:tierD-maintenance} reports which edits triggered staleness warnings and how the original and re-derived adjoints performed against the edited forward functions.

\begin{table}
\caption{Tier~D1 maintenance results. Intervals are 95\% Clopper–Pearson intervals. For the re-derivations, the hidden checks apply to the 12 Tier~B and C runs.}
{%
\begin{tabular}{@{}
>{\raggedright\arraybackslash}p{0.59\linewidth}
c
c@{}}
\toprule
Measure & Result & Interval \\
\midrule
Value-changing edits flagged as predicted (M1–M7)
& 70/70 & $[95,100]\,\%$ \\
Control edits flagged (M8a/b)
& 0/20 & $[0,17]\,\%$ \\
In-region comment or spacing edits flagged (M8c/d)
& 20/20 & — \\
Original adjoint failed installed \V{1}/\V{2} checks
& 69/70 & — \\
Original adjoint failed available hidden checks
& 48/49 & — \\
Re-derivations passed the harness and available hidden
\V{2}/\V{3} checks
& 20/20 & $[83,100]\,\%$ \\
Re-derivations passed with available hidden \V{1} also required
& 17/20 & $[62,97]\,\%$ \\
Re-derivations approved in the first round
& 19/20 & — \\
\bottomrule
\end{tabular}%
}
\label{tab:tierD-maintenance}
\end{table}

The post-edit hook flagged every M1–M7 target, and the standalone checker reported each target and exactly its predicted transitive dependents. Both checks behaved as predicted on the M8 edits. The M8c/d flags were false positives as indicators of a change in computation. The original adjoint of \texttt{debye3} for mutation M3 was the sole exception in both sets of numerical checks. That edit’s effect fell below the checks' sensitivity at the tested points.

The three additional failures under the stricter re-derivation criterion each occurred at a single hidden \V{1} point. In two cases, the finite-difference stencil straddled a branch boundary introduced by the edit. In the third case, the finite-difference reference was inaccurate.

During the MAGRATHEA Stage~B extension, the checker reported six adjoints for directly edited forward functions and three more through registered dependencies. All nine were re-derived and verified.

In the separate reuse experiment, we tested the existing dependent adjoints with the re-derived adjoints of \texttt{debye3} and \texttt{gmm\_beta}, both of which retained their signatures. Over the 40 combinations of dependent and mutation, the dependent adjoints passed their own \V{2}/\V{3} tests in all 40 and the hidden \V{2}/\V{3} tests in 35 of the 36 that have hidden tests. The edited forward calculation returned a NaN in the remaining hidden case. Requiring \V{1} as well gave 34 of 40 and 34 of 36 passes, respectively. With the stale callee adjoint instead, 10 of 12 dependents failed. These results provide preliminary evidence that a dependent adjoint need not be re-derived when its callee is re-derived with an unchanged signature; it suffices to retest it. 

\subsection{RQ4: ablations}\label{sec:res-rq4}

Table~\ref{tab:ablation-results} summarises the retrospective first-round comparison and the new Tier~B ablation runs.

\begin{table}
\caption{Ablation outcomes. A pass required the harness checks and the hidden tests where available. Intervals are 95\%
Clopper–Pearson intervals. The Layer~3 Tier~B \variant{no-reviewer} row is a subset of the retrospective Tier~A–C row. Costs are mean estimates per run in USD.}
{%
\begin{tabular}{@{}lcccc@{}}
\toprule
Variant & Layer & Passed & False successes & Mean cost \\
\midrule
\variant{no-reviewer} (Tiers~A–C)
& Source run & 214/221 $[94,99]\,\%$
& 1/221 $[0,2]\,\%$ & 1.84 \\
\midrule
\variant{full} (Tier~B)
& 3 & 25/25 $[86,100]\,\%$ & 0/25 & 1.67 \\
\variant{no-reviewer} (Tier~B)
& 3 & 25/25 $[86,100]\,\%$ & 0/25 & 1.04 \\
\variant{no-tbr}
& 4 & 5/5 $[48,100]\,\%$ & 0/5 & 1.42 \\
\variant{no-rules}
& 4 & 5/5 $[48,100]\,\%$ & 0/5 & 1.72 \\
\variant{no-skills}
& 4 & 5/5 $[48,100]\,\%$ & 0/5 & 1.54 \\
\variant{bare}
& 4 & 5/5 $[48,100]\,\%$ & 0/5 & 0.80 \\
\bottomrule
\end{tabular}%
}
\label{tab:ablation-results}
\end{table}

In the retrospective comparison, the first round passed for all 35 Tier~A runs and all 74 Tier~B runs. Across the 221 paired runs, the mean estimated cost was \$1.84 for the first writer round and \$3.12 for the full procedure. The sole first-round false success was a Layer~3 \texttt{integrate\_layer} run. The writer reported success, but the independent harness found a marginal \V{1} failure. The same submission passed the hidden checks.

The clearest contribution of review was in the Layer~3 MAGRATHEA composites. In five runs, the reconstructed first-round submissions passed the available tests, but reviewers traced NaNs on the non-finite retry path to the zero-seed defect described in Section~\ref{sec:res-rq1}. The hidden tests at the time did not exercise that path. Four of these five comparisons used reconstructions flagged as approximate. In a separate \texttt{rkf45\_step} run, the first writer round produced no adjoint, and the run passed after review. Review also identified structural issues such as R7 violations, with the variation described in Section~\ref{sec:res-rq1}.

Each of the four new Tier~B variants passed on all five functions. The \variant{bare} runs had the lowest mean cost, at \$0.80 compared with \$1.67 for the Layer~3 full runs. The \variant{no-skills} and \variant{bare} transcripts show that writers consulted installed adjoints and tests. The five passes per variant therefore establish that the observed derivations succeeded with reduced instructions in a code base containing worked examples. The sample leaves moderate differences in success rates unresolved.

\section{Discussion}\label{sec:discussion}

The results show that agent-written reverse-mode derivatives can be made inspectable and independently verifiable through a source-level transformation and a defined set of rules. The approach nevertheless involves trade-offs in execution time, memory use, verification effort and token cost. We discuss these trade-offs, the reviewer’s contribution, comparisons with established AD tools, and the study's practical limitations.

\subsection{What the representation buys and costs}

The principal benefit of the tapeless representation is that the transformation is explicit in the generated source. Forward and reverse assignments share the same expression text, with the assignment mode and statement order changed. The rules and to-be-recorded (TBR) analysis (sections \ref{sec:library} and \ref{sec:rules}) make the required intermediate values, control flow and adjoint propagation available for statement-by-statement inspection.

This representation avoids recording an operation tape at runtime, but exchanges recording for recomputation. In nested composites, an adjoint re-executes the forward computations of its callees, and this repetition compounds with call depth. In MAGRATHEA, recomputation accounted for 56\% of a reverse shooting-residual evaluation in Stage~A and 51\% in Stage~B. These costs do not translate directly into the cost of the complete likelihood gradient: using the default implicit differentiation driver, the objective and gradient together cost 1.54–1.59 primal solves in Stage~A and 1.62–1.78 in Stage~B.

The reduction in recording memory was substantial. For a profiled Stage~A shot, CoDiPack used a 442 MB tape, compared with 3.55 MB of peak heap use by the tapeless implementation. The corresponding Stage~B three-layer measurements were 451 MB and 30.3 MB. Note that the measurements compare CoDiPack’s tape allocation with the tapeless implementation’s peak heap use, rather than total process memory consumption.

On CUDA, the tapeless representation supports pointwise adjoint execution, with gradient accumulation determined by the sharing of each argument. Private adjoints are accumulated locally, shared adjoints use atomic additions, and uniform parameter gradients are reduced at block level by the calling kernel. This keeps device-specific reduction operations out of the generated adjoint code. In the Tier~B \texttt{roe\_flux} experiments, uncontended atomic accumulation showed no measurable overhead relative to private accumulation, although contended updates were not assessed.

The main limitation on device performance was the storage required to reverse loops. Loop-heavy kernels retain
per-iteration intermediate values in thread-local memory, contributing to adjoint execution costs of 9.9–30.2 times the primal, compared with 1.7 and 2.9 times for the straight-line kernels. Comparable optimised device timings were unavailable for Tier~C. More generally, selective recording or checkpointing could reduce the recomputation cost of nested composites at the expense of additional storage. The tapeless representation therefore changes, rather than eliminates, the trade-off between execution time and memory.

\subsection{Reviewer value and the limits of verification}
An important question is whether the additional agent review improves the reliability of the resulting adjoints, beyond the verification already performed by the writer and the independent test harness. To investigate this, we retrospectively evaluated the first-round writer submissions from the full-procedure runs, without incorporating subsequent reviewer feedback.

Of the 221 eligible first-round submissions, 214 passed the numerical verification criteria, including all 35 Tier~A and 74 Tier~B records. This suggests that review was not necessary to obtain numerically verified adjoints for many of the simpler functions. However, the writers followed the full procedure, so this retrospective comparison does not show how they would have performed in an independently executed procedure without review.

The MAGRATHEA failures discussed in section \ref{sec:res-rq1} illustrate the additional value of review: structural examination identified a defect that the available numerical tests had missed. Conversely, the inconsistent application of R7 reported in the same section shows that reviewer judgements are not entirely reproducible. Together, these findings suggest that review complements numerical verification, particularly for complex compositions, but its conclusions must be treated as fallible.

These findings distinguish structural review from numerical verification. Reviewer approval checks compliance with the source-level contract, while the independently executed harness and experimenter-controlled hidden tests assess
numerical and interface behaviour on specified cases. Neither provides a proof of correctness over all possible inputs and execution paths. Furthermore, the writer and reviewer used the same model in separate sessions. Review therefore provides an additional check, particularly for complex compositions, but these experiments do not establish its necessity for simpler functions.

\subsection{Comparison with established AD tools}

The comparisons with established AD tools in section \ref{sec:res-rq2} illustrate the consequences of different differentiation strategies. The tapeless implementation generally outperformed CoDiPack on individual functions and shallow compositions, but its advantage diminished or reversed in the deeper MAGRATHEA call tree. This reflects the trade-off between recording operations for subsequent reversal and recomputing intermediate values. The relative performance of the two approaches therefore depends on the structure and depth of the computation, as well as its memory requirements.

Enzyme was generally faster where it produced valid derivatives, demonstrating the performance advantages of compiler-level differentiation. However, the results raise concerns about its reliability in the tested configurations. Enzyme produced incorrect gradients for \texttt{gmm\_loglik} under particular optimisation settings, without reporting an error, and failed to differentiate MAGRATHEA’s adaptive layer integrator. These failures illustrate an important advantage of explicit source-level adjoints. When an agent-written derivative fails verification, its individual statements, intermediate values and adjoint propagation can be examined against the forward computation to identify the error. Although Enzyme’s generated intermediate representation can also be inspected, diagnosing errors in compiler-generated derivatives is substantially less accessible than examining explicit C++ source. Thus, the proposed approach offers not necessarily greater intrinsic correctness, but the ability to inspect, diagnose, and correct derivative implementations when numerical verification reveals a problem.

The broader GradBench comparisons support the competitive performance of the tapeless approach against several
operator-overloading tools. However, their different workloads and benchmarking conditions limit direct comparison with the matched-header results. More generally, the observed failures reinforce the importance of independent derivative verification, regardless of whether the derivative is generated through operator overloading, compiler transformation or agent-written source code.

\subsection{Cost and practical adoption}
The estimated cost of agent-based adjoint derivation was relatively small, ranging from approximately \$0.5–3.3
per run for the benchmark functions to \$4.5–16 for the deeper MAGRATHEA composites. These figures are based on published API list prices rather than actual expenditure. The total estimated cost was \$757.69 across 264 study runs, including review, failed runs and repetitions. In practice, the experiments were conducted using a Claude Max 5$\times$ subscription, with the total usage corresponding to approximately two weeks of subscription access. In the retrospective comparison, the full procedure had an estimated list-price cost of \$3.12 per run, compared with \$1.84 for the writer’s first round. These figures exclude the development of the library, rules and verification infrastructure, as well as experimenter effort. We did not compare the labour required for expert-written adjoints.

For practical adoption, the approach’s value extends beyond the initial derivation. The resulting adjoints are
ordinary C++ source code that can be compiled, executed and inspected independently of the agent. The registry and staleness checker also provide a mechanism for maintaining derivatives as the forward code evolves.
The maintenance experiments in section \ref{sec:res-rq3}, including the MAGRATHEA Stage~B extension, demonstrate the feasibility of detecting and re-deriving affected adjoints, although the longer-term maintenance costs remain unmeasured.

The approach is therefore most relevant where explicit, verifiable derivatives justify the initial investment in the supporting framework. The modest agent usage required for individual derivations is encouraging. However, the reported list-price estimates depend on model versions and pricing, while subscription-based usage is subject to separate limits. These results do not establish a general cost advantage over established AD tools or expert implementation.

\subsection{Threats to validity}

The principal limitation of the experimental design is that the procedure evolved during the study. We documented changes to the rules, library, and verification criteria, but comparisons across instruction layers do not represent a single fixed procedure. The ablations also provide limited evidence about the contribution of individual components: the no-reviewer comparison was retrospective, the other variants had few runs, and previously installed adjoints remained available as examples.

Generalisability is limited by using a single language-model family and a selected set of C++ functions. The public benchmark problems may have been encountered during model training, while the MAGRATHEA application required experimenter-directed extraction and numerical adaptations. The results therefore do not establish how reliably the procedure would operate on unfamiliar scientific software without such preparation.

Finally, numerical verification necessarily covers only selected inputs and execution paths, rather than proving correctness. Performance measurements were also limited to one hardware environment, with optimised Tier~C CUDA timings unavailable. These limitations qualify the generality of the results without diminishing the demonstrated feasibility of the approach.

\section{Conclusions}\label{sec:conclusions}

We have demonstrated that language-model agents can derive explicit, tapeless reverse-mode adjoints under a defined set of source-level transformation rules. The writer–reviewer procedure produced verified adjoints for the selected benchmark functions and an existing scientific application, MAGRATHEA, where we also validated the resulting derivatives at the application level. The approach combines source-level inspectability with independent numerical verification and automatically maintains derivatives as the forward code changes.

The results demonstrate competitive performance with established AD tools, particularly for individual functions and shallow compositions, together with substantially reduced recording memory. However, recomputation becomes increasingly expensive in deeper call trees. The study is also limited by its use of one language-model family, changes to the protocol during the experiments, and the finite coverage of numerical verification. The results therefore establish the approach’s feasibility under the tested conditions, rather than a general guarantee of derivative correctness or performance superiority.

The approach has subsequently been applied to L-Galaxies-AD and tested against CoDiPack, with the results to be reported separately in a forthcoming publication on that code. Further work includes checkpointing to reduce recomputation in nested composites, more selective detection of stale adjoints, and evaluation across additional language-model families and scientific applications.

\section*{Data Availability Statement}
\ifblindreview
\else
The source code for this study is available in the public GitHub repository at \url{https://github.com/greandrew/tad}.
\fi
Supporting materials include agent instructions, the verification harness, experimental protocols, run records, agent transcripts, hidden tests, benchmark configurations, mutation specifications, ablation variants, and analysis scripts. A versioned release corresponding to the results reported in this paper will be
archived with a permanent DOI upon publication.

\section*{Declaration on the Use of Generative AI}
Generative AI agents are the subject of this study, and their use in adjoint construction, review and experimental evaluation is described in the methodology. Claude Code (Fable 5.1 and Opus 5.5) was also used to develop the experimental framework and support testing and orchestration.

\section*{Ethics and Privacy Statement}

This study uses generative AI agents to construct and verify mathematical software, using numerical test cases and scientific source code without involving human participants or personal data. Although the suggested methodology could improve software development productivity and accessibility, relying on automatically generated adjoints without adequate independent verification could introduce numerical errors into scientific, engineering, or safety-critical applications. The rule-constrained derivation procedure, independent review, verification of numerical results and preservation of experimental records
are intended to mitigate these risks and support transparency, reproducibility and accountability.

\bibliographystyle{ACM-Reference-Format}
\bibliography{green_book.bib}

\appendix

\section{Math library partials and canonical forms}
\label{app:partials}

\subsection{Elementary functions and local partials}
The mathematical library implements 21 named elementary functions, including two forms of \texttt{pow}. Each function provides scalar, forward-mode \texttt{dual} and expression-template interfaces. The latter two share the same local partial derivatives, avoiding separate implementations of the derivative formulae for forward and reverse modes.

Tables~\ref{tab:partials-unary} and \ref{tab:partials-binary} give the mathematical partials on their differentiable domains. The implementation also specifies branch-selection conventions at nondifferentiable points, discussed below.

\begin{table}
\caption{Unary elementary functions and local derivatives. The variable is $u$ and $f'=df/du$.
\label{tab:partials-unary}}
{
\begin{tabular}{@{}lll@{}}
\toprule
Function & $f(u)$ & $f'(u)$ \\
\midrule
\texttt{sin}   & $\sin u$       & $\cos u$ \\
\texttt{cos}   & $\cos u$       & $-\sin u$ \\
\texttt{tan}   & $\tan u$       & $1/\cos^2 u$ \\
\texttt{exp}   & $e^u$          & $e^u$ \\
\texttt{log}   & $\log u$       & $1/u$ \\
\texttt{log1p} & $\log(1+u)$    & $1/(1+u)$ \\
\texttt{log10} & $\log_{10}u$   & $1/(u\log 10)$ \\
\texttt{expm1} & $e^u-1$        & $e^u$ \\
\texttt{sqrt}  & $\sqrt{u}$     & $1/(2\sqrt{u})$ \\
\texttt{cbrt}  & $\sqrt[3]{u}$  & $1/(3\sqrt[3]{u}^{,2})$ \\
\texttt{abs}   & $|u|$           & $s_+(u)$ \\
\texttt{tanh}  & $\tanh u$      & $1/\cosh^2 u$ \\
\texttt{sinh}  & $\sinh u$      & $\cosh u$ \\
\texttt{cosh}  & $\cosh u$      & $\sinh u$ \\
\texttt{atan}  & $\arctan u$    & $1/(1+u^2)$ \\
\texttt{erf}   & $\operatorname{erf}(u)$
& $2e^{-u^2}/\sqrt{\pi}$ \\
\bottomrule
\end{tabular}}
\end{table}

\begin{table}
\caption{Binary elementary functions and their local partials. The constant-exponent form of \texttt{pow} has only one differentiated argument.
\label{tab:partials-binary}}
{
\begin{tabular}{@{}lll@{}}
\toprule
Function & $\partial f/\partial u$
& $\partial f/\partial v$ \\
\midrule
$\operatorname{pow}(u,v)$
& $vu^{v-1}$ & $u^v\log u$ \\

$\operatorname{pow}(u,c)$
& $cu^{c-1}$ & — \\

$\min(u,v)$
& $\mathbf{1}{u\leq v}$ & $\mathbf{1}{v<u}$ \\

$\max(u,v)$
& $\mathbf{1}{u\geq v}$ & $\mathbf{1}{v>u}$ \\

$\operatorname{atan2}(u,v)$
& $\dfrac{v}{u^2+v^2}$
& $-\dfrac{u}{u^2+v^2}$ \\

$\operatorname{hypot}(u,v)$
& $\dfrac{u}{\sqrt{u^2+v^2}}$
& $\dfrac{v}{\sqrt{u^2+v^2}}$ \\
\bottomrule
\end{tabular}}
\end{table}

The \texttt{abs}, \texttt{min} and \texttt{max} functions are implemented as selects rather than through the corresponding standard-library functions. Their selection conventions are
\begin{equation}
    s_+(u)=
\begin{cases}
+1, & u\geq 0,\\
-1, & u<0,
\end{cases}
\end{equation}
with \texttt{min} and \texttt{max} selecting their first argument at equality. Consequently, the derivative at a tie equals the selected branch, rather than an average of the two partials. These conventions apply consistently on host and device.

The partial derivatives are evaluated at the primal values retained by the forward sweep. For numerical stability, the implementations of \texttt{expm1} and \texttt{tanh} evaluate their derivatives as $e^u$ and $1/\cosh^2 u$, respectively, rather than recovering them from the computed function values. The latter forms would suffer cancellation when $e^u-1$ or
$\tanh u$ is close to its limiting value.

The derivatives are subject to their usual mathematical domains. In particular, the general variable-exponent form of \texttt{pow} requires a positive base for its real-valued derivative with respect to the exponent; \texttt{atan2} and \texttt{hypot} are not differentiable at the origin. The mathematical contract does not assign singular partials artificial finite values.

A scalar argument contributes no adjoint. Its local partial is not evaluated, so, for example, \texttt{pow(u,c)} does not evaluate a logarithmic partial with respect to the constant exponent.

Finally, reverse assignment consumes the output adjoint before propagating derivatives. If that adjoint is exactly zero, propagation is skipped, and no local partials are evaluated. This prevents discarded computations containing non-finite values from contaminating otherwise valid adjoints through products such as $0\cdot\mathrm{NaN}$. It does not establish finite derivatives for computations with non-finite inputs or nonzero seeds.

\subsection{Canonical forms}

The construction discipline requires forward and reverse sweeps to match statements and execution paths, except for control flow, external state, and function calls. Table~\ref{tab:canonical-forms} summarises the principal canonical forms.

\begin{table}
\caption{Canonical forms used in adjoint construction.
\label{tab:canonical-forms}}
{
\begin{tabular}{@{}p{0.21\linewidth}p{0.72\linewidth}@{}}
\toprule
Construct & Required representation \\
\midrule

Branch (R4) &
Record the forward branch decision as a Boolean
and reuse it during reversal. \\

Fixed loop (R5) &
Use the compile-time iteration count, reversing
the iterations and retaining necessary per-iteration
state. \\

Bounded loop (R5) &
Record the executed iteration count in an integer,
with storage sized to the specified compile-time
bound. Reverse only the executed iterations. \\

Host-only loop (R5) &
Use dynamically growing per-iteration storage in
\texttt{std::deque} and record the executed count.
The function is not callable on CUDA. \\

Snapshot (R6) &
Copy the pre-update value of externally mutable
state before overwriting it. Reverse the update
using the preserved value. \\

Composite call &
Call the primal function on values during the
forward sweep and its adjoint at the mirrored
position during reversal. \\

In-out call &
Represent pre- and post-state separately, using
\texttt{aad::call\_io} to restore the pre-state
and propagate the post-state seed. \\

Array call &
Use \texttt{aad::call\_io\_fwd} and
\texttt{aad::call\_io} with matching arguments
for composite calls involving arrays. \\

Shared leaf (R9) &
Use \texttt{aad::shared} for adjoint storage that
multiple device threads may update. Uniform
parameter reductions belong to the kernel wrapper. \\

Passive computation (R7) &
Evaluate computations on plain values once in the
forward sweep. They have no reverse statements;
any required real-valued derivative must be
supplied by the forward computation. \\
\bottomrule
\end{tabular}}
\end{table}

\subsubsection{Control flow}
For a conditional statement, the forward sweep records the selected branch as a Boolean. The reverse sweep uses that same Boolean rather than re-evaluating the predicate. This is essential when a condition depends on state that may change during execution.

For a loop representing a recurrence
\begin{equation}
    u_{k+1}=G_k(u_k),\qquad k=0,\ldots,N-1,
\end{equation}
the reverse sweep traverses $k=N-1,\ldots,0$, using the primal values associated with each executed iteration. Fixed and bounded loops retain their required state in statically sized storage. Host-only loops may use dynamically allocated storage.

The executed iteration count is treated as discrete control information. Where it changes with the inputs, the derivative is that of the selected execution path, as for a conditional statement.

\subsubsection{Mutable state and composite calls}
A value copy of an \texttt{ad} object must use the identity function \texttt{+x}, instead of a direct object copy, because the latter would also copy its adjoint accumulator. Snapshots therefore preserve primal values without transferring adjoint state.

An ordinary composite call invokes the primal callee on values during the forward sweep. At the mirrored position, the corresponding adjoint function is called using the original differentiated arguments and the output whose seed is to be consumed. The callee recomputes the primal intermediates it needs for its own reverse sweep.

For a composite function with in-out parameters, represent pre- and post-update states separately. The \texttt{aad::call\_io} interface constructs a temporary state holding the pre-update value and post-update seed, invokes the callee’s adjoint, and transfers the resulting pre-state adjoint back to its source.

Composite calls involving arrays use the paired \texttt{aad::call\_io\_fwd} and \texttt{aad::call\_io} interfaces, which preserve the same argument structure across the forward and reverse sweeps.

\subsubsection{Passive computations and shared leaves}
Computations involving only plain values, including discrete searches, indices, and the iteration count, do not require adjoint statements. Their results may control differentiated operations, but no derivative is propagated through the passive computation itself. Where a real-valued passive result depends continuously on a differentiated input, its derivative must be represented explicitly in the forward computation, for example through an implicit-function derivative
of a converged root. The adjoint does not invent derivatives absent from the forward function.

On CUDA devices, thread-private adjoints accumulate directly. Shared-scattered arguments use \texttt{aad::shared}, which performs atomic accumulation on device. Uniform parameters instead accumulate into thread-private storage, with reductions performed by the calling kernel. These operations stay outside the generated adjoint’s source-level control flow.

\subsection{Scope of the correctness argument}
The correctness result in proposition \ref{prop:mirror} applies to differentiable straight-line computations with correct local partial derivatives and the necessary primal values available during reversal. The canonical forms above preserve the executed statement sequence and its dependencies, so the same chain-rule argument applies to a fixed execution trace. They do not establish differentiability across control-flow changes, nor do they guarantee numerical accuracy in floating-point arithmetic. Compliance with the construction rules must therefore be assessed separately from the numerical checking described in section \ref{sec:verification}.

\section{Per-function results}\label{app:perfunction}
This appendix provides the per-function measurements underlying sections \ref{sec:res-rq1} and \ref{sec:res-rq2}. ``Verified'' denotes a run approved by the reviewer and passing the installed V1--V3 harness, without a blinding violation; first’’ denotes approval at the first review, which is recorded independently of the final run status. Costs are mean API-list-price estimates per run in US dollars, not amounts paid, and wall times are medians of complete runs in minutes. V1 is the largest recorded relative finite-difference error and V2 the largest recorded \emph{absolute} tangent–adjoint residual across the corresponding runs. The V2 residual is not normalised: its magnitude depends on the physical units and scale of each function, and must be assessed against the condition-aware criterion of section \ref{sec:verification}.

Performance is reported as $T_{\mathrm{adj}}/T_{\mathrm{primal}}$ for the installed adjoint, measured separately from the derivation runs on the host with GCC~13 at \texttt{-O2}. Ranges denote the minimum and maximum across the specified benchmark configurations, not uncertainty intervals or variation between agent runs. Results obtained with different instruction layers are reported separately.

\subsection*{Tier A: GradBench}

\begin{table}
\caption{Tier A: per-function outcomes at instruction layer 1. Cost is mean per run; time is median per run; the execution ratio is for the installed \texttt{r0} adjoint.\label{tab:app-perfunction-A}}{%
\setlength{\tabcolsep}{3pt}%
\small
\begin{tabular}{@{}lccrrccl@{}}
\toprule
Function & Verified & First & Cost (\$) & Wall (min) & V1 max & V2 max & Adj/primal \\
\midrule
\texttt{gmm\_beta} & 5/5 & 4/5 & 1.43 & 4.2 & $4.1\times10^{-10}$ & $7.1\times10^{-15}$ & 2.44–3.50 \\
\texttt{gmm\_loglik} & 5/5 & 5/5 & 1.27 & 4.4 & $3.5\times10^{-10}$ & $1.3\times10^{-15}$ & 3.38–5.05 \\
\texttt{gmm\_log\_wishart} & 5/5 & 5/5 & 1.20 & 3.9 & $6.7\times10^{-10}$ & $1.4\times10^{-14}$ & 2.06–3.97 \\
\texttt{ba\_reproj} & 5/5 & 5/5 & 1.50 & 5.1 & $7.9\times10^{-8}$ & $3.4\times10^{-13}$ & 3.41 \\
\texttt{ba\_weight} & 5/5 & 5/5 & 0.58 & 1.8 & $4.9\times10^{-12}$ & $5.6\times10^{-17}$ & 1.82 \\
\texttt{llsq\_term} & 5/5 & 2/5 & 2.01 & 7.1 & $5.2\times10^{-10}$ & $8.9\times10^{-15}$ & 3.49 \\
\texttt{ode\_rk4\_step} & 5/5 & 5/5 & 1.13 & 3.9 & $2.1\times10^{-11}$ & $4.4\times10^{-16}$ & 4.47–7.43 \\
\bottomrule
\end{tabular}%
}
\end{table}
We derived each of the seven functions five times. The reported performance ranges cover the tested GradBench
problem-size configurations (five for each GMM function, three for \texttt{ode\_rk4\_step}, and one for the other functions). Tier~A has no independent hidden tests.

\subsection*{Tier B: classical numerical kernels}

\begin{table}
\caption{Tier B: per-function derivation outcomes by instruction layer. All five functions have five runs per layer. Cost is the mean per run; wall time is the median per run.\label{tab:app-perfunction-Blayers}}{%
\footnotesize
\setlength{\tabcolsep}{3pt}%
\begin{tabular}{@{}lcccrr@{}}
\toprule
Function & Layer & Verified & First & Cost (\$) & Wall (min) \\
\midrule
\texttt{roe\_flux} & 1 & 5/5 & 5/5 & 1.75 & 6.5 \\
\texttt{roe\_flux} & 2 & 5/5 & 5/5 & 1.81 & 6.6 \\
\texttt{roe\_flux} & 3 & 5/5 & 5/5 & 1.98 & 7.1 \\
\texttt{burgers\_steps} & 1 & 5/5 & 5/5 & 1.52 & 5.1 \\
\texttt{burgers\_steps} & 2 & 5/5 & 5/5 & 1.79 & 6.5 \\
\texttt{burgers\_steps} & 3 & 5/5 & 4/5 & 2.16 & 6.9 \\
\texttt{lorenz\_rk4} & 1 & 5/5 & 5/5 & 1.45 & 4.3 \\
\texttt{lorenz\_rk4} & 2 & 4/5 & 5/5 & 1.26 & 4.2 \\
\texttt{lorenz\_rk4} & 3 & 5/5 & 5/5 & 1.22 & 4.2 \\
\texttt{stencil\_inplace} & 1 & 5/5 & 5/5 & 1.50 & 5.1 \\
\texttt{stencil\_inplace} & 2 & 5/5 & 5/5 & 1.50 & 5.2 \\
\texttt{stencil\_inplace} & 3 & 5/5 & 4/5 & 1.82 & 5.4 \\
\texttt{piecewise\_mix} & 1 & 5/5 & 5/5 & 1.11 & 3.7 \\
\texttt{piecewise\_mix} & 2 & 5/5 & 5/5 & 1.14 & 4.1 \\
\texttt{piecewise\_mix} & 3 & 5/5 & 5/5 & 1.18 & 4.2 \\
\bottomrule
\end{tabular}%
}
\end{table}
Layer~2’s single non-verified run was a blinding violation in \texttt{lorenz\_rk4} rather than a numerical
verification failure. No Tier~B run produced a false success; hidden tests passed on all 75 runs across the
three layers.

\begin{table}
\caption{Tier B: worst V1 and V2 errors under layer 3, and host execution ratios for the separately timed layer-1 adjoints.\label{tab:app-perfunction-Bchecks}}{%
\setlength{\tabcolsep}{3pt}%
\begin{tabular}{@{}lccl@{}}
\toprule
Function & V1 max (layer 3) & V2 max (layer 3) & Adj/primal (layer 1) \\
\midrule
\texttt{roe\_flux} & $4.7\times10^{-9}$ & $5.3\times10^{-15}$ & 3.69 \\
\texttt{burgers\_steps} & $1.4\times10^{-9}$ & $1.4\times10^{-12}$ & 3.77 \\
\texttt{lorenz\_rk4} & $1.3\times10^{-9}$ & $2.7\times10^{-15}$ & 3.02 \\
\texttt{stencil\_inplace} & $1.7\times10^{-14}$ & $5.0\times10^{-16}$ & 4.53 \\
\texttt{piecewise\_mix} & $3.4\times10^{-10}$ & $8.9\times10^{-16}$ & 2.07 \\
\bottomrule
\end{tabular}%
}
\end{table}
The timing records for Tier~B refer to the installed layer-1 \texttt{r0} adjoints; they do not imply any layer-3 performance measurement.

\subsection*{Tier C: MAGRATHEA}

\begin{table}
\caption{Tier C, Stage A: installed per-function results. The three highest-level composites use instruction layer 4; the remaining functions use layer 3.\label{tab:app-perfunction-CA}}{%
\setlength{\tabcolsep}{3pt}%
\small
\begin{tabular}{@{}lcccrrccl@{}}
\toprule
Function & Layer & Verified & First & Cost (\$) & Wall (min) & V1 max & V2 max & Adj/primal \\
\midrule
\texttt{debye3} & 3 & 5/5 & 5/5 & 1.82 & 6.8 & $2.0\times10^{-10}$ & $8.0\times10^{-15}$ & 10.09 \\
\texttt{rkf45\_hnew} & 3 & 5/5 & 5/5 & 1.86 & 7.0 & $1.1\times10^{-7}$ & $4.1\times10^{11}$ & 2.66 \\
\texttt{mode8\_loglik} & 3 & 5/5 & 5/5 & 1.04 & 3.3 & $5.5\times10^{-15}$ & $1.1\times10^{-13}$ & 22.02 \\
\texttt{eos\_press} & 3 & 4/5 & 4/5 & 2.36 & 8.4 & $1.1\times10^{-9}$ & $2.3\times10^{-13}$ & 5.34 \\
\texttt{eos\_dP} & 3 & 5/5 & 5/5 & 1.87 & 6.1 & $8.5\times10^{-10}$ & $2.8\times10^{-14}$ & 5.17 \\
\texttt{eos\_density} & 3 & 5/5 & 4/5 & 3.72 & 11.5 & $2.0\times10^{-10}$ & $2.5\times10^{-16}$ & 5.33 \\
\texttt{eos\_dTdm} & 3 & 5/5 & 5/5 & 1.82 & 6.3 & $6.5\times10^{-8}$ & $7.3\times10^{24}$ & 5.98 \\
\texttt{hydro\_rhs} & 3 & 5/5 & 5/5 & 2.31 & 7.9 & $4.8\times10^{-7}$ & $8.1\times10^{31}$ & 6.59 \\
\texttt{rkf45\_step} & 3 & 5/5 & 4/5 & 3.15 & 12.0 & $6.5\times10^{-8}$ & $2.0\times10^{36}$ & 7.27 \\
\texttt{evolve\_step} & 4 & 5/5 & 2/5 & 6.08 & 25.4 & $7.2\times10^{-9}$ & $2.8\times10^{-14}$ & 8.55 \\
\texttt{integrate\_layer} & 4 & 5/5 & 3/5 & 13.75 & 68.3 & $9.0\times10^{-7}$ & $1.2\times10^{-10}$ & 8.74–10.01 \\
\texttt{shot\_residual} & 4 & 5/5 & 3/5 & 7.64 & 46.0 & $8.6\times10^{-7}$ & $6.3\times10^{-9}$ & 10.49 \\
\bottomrule
\end{tabular}%
}
\end{table}
These 60 derivation runs comprise 59 verified outcomes, 50 first-round approvals and 60 successful frozen hidden tests. The unverified \texttt{eos\_press} run was a blinding violation. For \texttt{integrate\_layer}, the host ratio spans the mantle and core integrations. The very large absolute V2 residuals for some EOS and
hydrostatic functions reflect their physical scales; they are not relative errors.

\begin{table}
\caption{Tier C, Stage B: layer-4 re-derivation and performance after the three-layer extension. Stage B has unequal numbers of runs per function.\label{tab:app-perfunction-CB}}{%
\setlength{\tabcolsep}{3pt}%
\small
\begin{tabular}{@{}lccrrccl@{}}
\toprule
Function & Verified & First & Cost (\$) & Wall (min) & V1 max & V2 max & Adj/primal \\
\midrule
\texttt{eos\_press} & 5/5 & 5/5 & 1.80 & 5.5 & $1.1\times10^{-9}$ & $1.1\times10^{-13}$ & 3.08–5.20 \\
\texttt{eos\_dP} & 2/2 & 2/2 & 2.24 & 7.4 & $8.5\times10^{-10}$ & $4.3\times10^{-14}$ & 3.15–5.11 \\
\texttt{eos\_density} & 1/1 & 1/1 & 3.74 & 12.9 & $1.1\times10^{-13}$ & $3.6\times10^{-16}$ & 3.58–5.21 \\
\texttt{eos\_dTdm} & 1/1 & 1/1 & 1.77 & 6.9 & $6.5\times10^{-8}$ & $3.4\times10^{-13}$ & 3.24–5.85 \\
\texttt{hydro\_rhs} & 1/1 & 1/1 & 2.65 & 9.9 & $6.6\times10^{-9}$ & $2.5\times10^{-1}$ & 4.79–6.44 \\
\texttt{rkf45\_step} & 1/1 & 1/1 & 3.07 & 13.4 & $3.8\times10^{-10}$ & $4.7\times10^{12}$ & 5.71–7.16 \\
\texttt{evolve\_step} & 1/1 & 1/1 & 4.30 & 18.3 & $3.5\times10^{-10}$ & $3.8\times10^{11}$ & 8.42 \\
\texttt{integrate\_layer} & 1/1 & 0/1 & 12.47 & 37.8 & $9.9\times10^{-7}$ & $6.7\times10^{-7}$ & 7.22–11.14 \\
\texttt{shot\_residual} & 1/1 & 1/1 & 14.10 & 74.9 & $2.5\times10^{-7}$ & $7.3\times10^{-11}$ & 11.16–11.21 \\
\bottomrule
\end{tabular}%
}
\end{table}
All 14 Stage~B runs were verified and passed their hidden tests; 13 obtained approval on the first attempt. For functions supporting multiple planetary materials, execution-time ranges cover the available material-specific benchmarks; for \texttt{integrate\_layer}, the core, mantle and water-layer benchmarks are included. The \texttt{shot\_residual} range includes the baseline and three-layer objective configurations. These benchmark variants are not additional derivation runs.

\begin{table}
\caption{Tier C: earlier, non-installed derivation conditions retained for completeness. Layer 3 entries here concern the high-level composites superseded by layer 4.\label{tab:app-perfunction-Chistorical}}{%
\setlength{\tabcolsep}{3pt}%
\begin{tabular}{@{}lcccrrcc@{}}
\toprule
Function & Layer & Verified & First & Cost (\$) & Wall (min) & V1 max & V2 max \\
\midrule
\texttt{debye3} & 2 & 5/5 & 5/5 & 1.90 & 7.2 & $2.8\times10^{-7}$ & $6.8\times10^{-15}$ \\
\texttt{rkf45\_hnew} & 2 & 5/5 & 5/5 & 1.86 & 6.8 & $2.5\times10^{-7}$ & $6.4\times10^{1}$ \\
\texttt{mode8\_loglik} & 2 & 5/5 & 5/5 & 0.88 & 3.0 & $7.6\times10^{-11}$ & $3.4\times10^{-13}$ \\
\texttt{eos\_press} & 2 & 5/5 & 4/5 & 2.30 & 7.1 & $2.9\times10^{-10}$ & $5.7\times10^{-14}$ \\
\texttt{eos\_dP\_fd} & 2 & 0/5 & 0/5 & 9.00 & 32.6 & $3.4\times10^{-5}$ & $1.9\times10^{-9}$ \\
\texttt{evolve\_step} & 3 & 5/5 & 5/5 & 4.78 & 20.5 & $1.1\times10^{-8}$ & $7.1\times10^{-14}$ \\
\texttt{integrate\_layer} & 3 & 2/5 & 2/5 & 17.10 & 97.3 & $9.6\times10^{-7}$ & $1.7\times10^{-10}$ \\
\texttt{shot\_residual} & 3 & 2/5 & 1/5 & 12.35 & 92.2 & $8.1\times10^{-7}$ & $8.6\times10^{-11}$ \\
\bottomrule
\end{tabular}%
}
\end{table}
The layer-2 \texttt{eos\_dP\_fd} formulation failed all five derivations under the then-current verification criteria and was replaced by an analytic formulation. The early layer-3 failures of \texttt{integrate\_layer} and \texttt{shot\_residual} helped motivate the layer-4 rule that a zero adjoint seed does not evaluate local partials. Historical results are not pooled with the final installed conditions in Tables~\ref{tab:app-perfunction-CA} and \ref{tab:app-perfunction-CB}.
\end{document}